\PassOptionsToPackage{table}{xcolor}
\documentclass{article}

\usepackage{microtype}
\usepackage{graphicx}
\usepackage{subcaption}
\usepackage{booktabs} 

\usepackage{hyperref}

\usepackage[preprint]{icml2027}

\usepackage{amsmath}
\usepackage{amssymb}
\usepackage{mathtools}
\usepackage{amsthm}

\usepackage{url}
\usepackage{comment}
\usepackage{multirow}
\usepackage{xcolor}
\usepackage{tabularx}
\usepackage{placeins}

\usepackage[capitalize,noabbrev]{cleveref}

\theoremstyle{plain}
\newtheorem{theorem}{Theorem}[section]

\theoremstyle{definition}

\theoremstyle{remark}

\usepackage[textsize=tiny]{todonotes}

\icmltitlerunning{FamilySpaceV2: Joint Composition and Structure Control for Crystal Generation}

\begin{document}

\twocolumn[
  \icmltitle{FamilySpaceV2: Joint Composition and Structure Control\\ for Crystal Generation}



  \icmlsetsymbol{equal}{*}

  \begin{icmlauthorlist}
    \icmlauthor{Haowei Hua}{yyy}
    \icmlauthor{Wanyu Lin}{yyy}
  \end{icmlauthorlist}
  
    \icmlaffiliation{yyy}{Department of Computing, The Hong Kong Polytechnic University, Hong Kong SAR, China}
  
    \icmlcorrespondingauthor{Wanyu Lin}{wanyu.lin@polyu.edu.hk}

  \icmlkeywords{Machine Learning, ICML}

  \vskip 0.3in
]



\printAffiliationsAndNotice{}  

\begin{abstract}
Material properties depend on both chemical composition and crystal structure, making joint control of these two aspects important for targeted materials discovery. However, existing generative models primarily focus on either composition or structure control, while their joint control remains relatively underexplored. In this work, we propose FamilySpaceV2, a flow matching framework for joint composition and structure control. 
We first observe that atomic species representations in different crystal generative models exhibit strong local agreement in elemental family membership. Motivated by this observation, we construct a multi-source
distribution that enables elemental family control through source selection.
We further incorporate symmetry-constrained geometric modeling and group averaging to preserve the prescribed crystallographic symmetry throughout generation. FamilySpaceV2 integrates these two mechanisms into a unified framework, enabling flexible composition and structure control without additional model training or guidance. Experiments on MP-20 and MPTS-52 demonstrate competitive crystal generation performance, while comparisons with existing controllable generative models demonstrate superior performance in joint composition and structure control. Code is available at \url{https://github.com/hhw11/FamilySpaceV2}
\end{abstract}

\section{Introduction}
\label{sec:introduction}
The discovery of crystalline materials with desired properties is central to advances in energy storage, catalysis, electronics, and other emerging technologies. Conventional computational materials discovery relies heavily on first-principles methods such as density functional theory (DFT) to evaluate candidate crystal structures \cite{potyrailo2011combinatorial,maier2019early,jain2011high}. Although these calculations can provide accurate estimates of material properties, their high computational cost limits the number of candidates that can be examined, making large-scale exploration of the vast design space spanning chemical compositions and crystal structures challenging.

To accelerate this process, deep generative models have emerged as a promising approach for learning the distribution of known crystal structures and directly proposing new candidate materials~\cite{xie2022crystal,jiao2023diffcsp,miller2024flowmm,zeni2025generative,zhang2026crystalrepa,levy2026diffusion,liu2026epflow,kuba2026offline,fang2026ferrogen}. These models can jointly generate atomic species, fractional coordinates, and lattice parameters, enabling exploration beyond materials already recorded in existing databases. However, when used for unconditional generation, these models explore a vast compositional and structural space without targeting specific material requirements. In contrast, practical materials discovery often seeks candidates satisfying predefined compositional or structural constraints. Controllable generation is therefore important for directing this exploration toward specific design objectives.

Early approaches to controllable generation introduced target information through conditional embeddings or property predictors to control properties such as formation energy and band gap~\cite{ren2022invertible,ye2024cdvae}. More recent approaches adopt classifier-free guidance to accommodate diverse chemical and physical conditions within a unified generative framework~\cite{zeni2025generative,park2026guiding,park2025exploration,luo2025crystalflow}. Autoregressive models offer an alternative approach by incorporating different types of conditions into sequential crystal generation~\cite{antunes2024crystal,gruver2024finetuned,cao2025space,kazeev2025wyckoff}. In parallel, increasing attention has been devoted to explicitly preserving crystallographic symmetry during generation. Recent diffusion and flow matching models incorporate structural constraints derived from space groups directly into the generation process to satisfy prescribed symmetry requirements~\cite{jiao2024diffcsppp,levy2025symmcd,chang2026space,puny2026space}.

Given the progress in controlling crystallographic symmetry, a complementary question is how to effectively explore the compositional space of crystalline materials using generative models. In materials research, elemental substitution is a widely used strategy for discovering new compounds and tuning material properties~\cite{hautier2011data,wang2021predicting,merchant2023scaling}. By varying the constituent elements while retaining desired structural characteristics, researchers can explore a range of chemically related materials with potentially different properties. For generative models, the ability to jointly control chemical composition and crystallographic symmetry would facilitate such exploration. However, despite recent advances in controllable crystal generation, relatively little attention has been paid to flexible composition control under prescribed crystallographic symmetry constraints.

To address this gap, we propose FamilySpaceV2, a flow matching framework for jointly controlling the elemental family composition and crystallographic symmetry of generated crystals. 
Motivated by the observation that nearby atomic species representations typically correspond to elements of the same family across different crystal generative models,
we construct a multi-source distribution consisting of Gaussian components, each associated with an elemental family. During training, samples from each source component are paired with atomic species representations from the corresponding family. At inference, selecting different source components enables control over elemental families without fixing the specific elements. For structure control, we generate the coordinate parameters of Wyckoff orbits and reconstruct the full atomic coordinates through the corresponding affine maps, while constraining the lattice parameters according to the target space group. We further apply group averaging to the predicted coordinate velocities to enforce equivariance under the prescribed symmetry operations. Together, these mechanisms preserve the prescribed crystallographic symmetry throughout the flow. By assigning an elemental family to each Wyckoff orbit, we combine compositional and structural constraints into a single generation template, enabling flexible joint control without additional classifiers or guidance models.

\section{Related Work}
\label{sec:related_work}


\paragraph{Conditional crystal generation.}
Alongside advances in unconditional generation~\cite{xie2022crystal,jiao2023diffcsp,miller2024flowmm,zeni2025generative,sriram2024flowllm,yi2026crystaldit}, increasing attention has been devoted to controllable crystal generation. 
Early conditional crystal generation approaches incorporate target material properties, such as formation energy and band gap, through conditional embeddings or property predictors~\cite{ren2022invertible,ye2024cdvae}. More recent methods adopt classifier-free guidance to support different generation conditions. MatterGen~\cite{zeni2025generative} enables control over chemical systems, space groups, and material properties through conditional fine-tuning and classifier-free guidance, while CrystalFlow~\cite{luo2025crystalflow} incorporates classifier-free guidance into a flow matching framework. Text-guided methods, such as Chemeleon~\cite{park2025exploration} and TGDMat~\cite{das2025periodic}, further enable crystal generation from textual descriptions of chemical and structural requirements. Beyond these conditioning mechanisms, Chemeleon2~\cite{park2026guiding} and MatInvent~\cite{chen2026accelerating} employ reinforcement learning to guide the generative process toward crystals with desired material properties.
Autoregressive models provide an alternative approach to crystal generation by representing crystal structures as discrete sequences. CrystaLLM~\cite{antunes2024crystal} generates crystals in the crystallographic information file (CIF) format, allowing compositional and structural information to be specified through input prompts. Gruver et al.~\cite{gruver2024finetuned} fine-tune pretrained large language models to support conditional generation. 
Recently, FamilySpace \cite{hua2026familyspace} introduced a composition control mechanism for latent flow matching models, enabling control over elemental compositions through source selection without additional training.

\paragraph{Symmetry-constrained crystal generation.}
Recent studies have explicitly incorporated crystallographic symmetry into the generation process through space group constraints and Wyckoff-based representations, enabling greater control over generated crystal structures~\cite{jiao2024diffcsppp,kazeev2025wyckoff,kelvinius2025wyckoffdiff,karmush2026symadit}. CrystalFormer~\cite{cao2025space} autoregressively generates symmetry-inequivalent atomic species and positions, while SymmCD~\cite{levy2025symmcd} and SGEquiDiff~\cite{chang2026space} incorporate crystallographic symmetry into diffusion-based generation. SGFM~\cite{puny2026space} introduces a symmetry-preserving flow matching framework that enables crystal generation conditioned on a given space group and occupied Wyckoff positions.

\begin{figure*}[t]
    \centering
    \includegraphics[width=\textwidth]{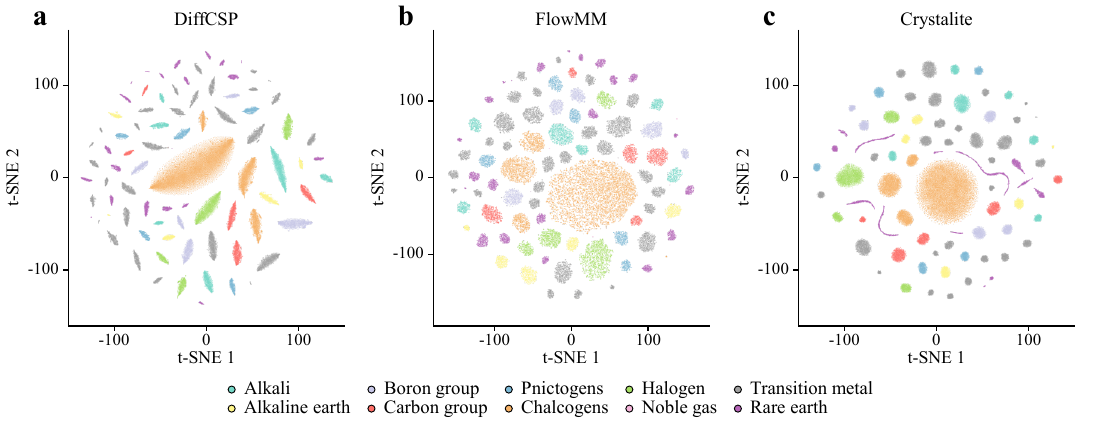}
\caption{\textbf{Chemical organization of atomic species
representations in crystal generative models.}
We visualize the final hidden representations used for atomic species prediction in (a) DiffCSP~\cite{jiao2023diffcsp}, (b) FlowMM~\cite{miller2024flowmm}, and (c) Crystalite~\cite{veljkovic2026crystalite} using t-SNE. Each point represents the hidden representation of an atom and is colored according to its elemental family. Despite differences in model architectures and
atomic species modeling approaches, nearby representations typically correspond to elements of the same family across all three models. Further analysis is provided in Appendix~\ref{app:family_representation_analysis}, and related studies are discussed in Section~\ref{sec:related_work}.}
    \label{fig:tsne}
\end{figure*}


\paragraph{Elemental family clustering in learned representations.}
Elemental family clustering, as shown in Figure~\ref{fig:tsne}, is not unique to crystal generative models but has also been observed in other representation learning methods in materials science.
Early studies, such as Atom2Vec~\cite{zhou2018learning} and
Mat2Vec~\cite{tshitoyan2019unsupervised}, demonstrated that elemental
representations learned from chemical compositions and scientific
literature, respectively, recover meaningful chemical relationships
consistent with the periodic table.
Similar phenomena have been reported in composition-based property
prediction~\cite{jha2018elemnet} autoregressive crystal
generation~\cite{antunes2024crystal}, cross-modal contrastive
learning~\cite{park2025exploration}, and machine learning interatomic
potentials~\cite{chen2019graph,zhang2024dpa}.
Recent studies on the Platonic representation of foundation
interatomic potentials~\cite{li2026platonic} further revealed
consistent periodic chemical organization across independently
trained models.
These observations suggest that elemental family organization is
a recurring phenomenon in learned chemical representations,
potentially reflecting the underlying chemical regularities shared
across different learning objectives and architectures.
Our work builds on these observations by exploiting the chemical organization of continuous atomic species representations to enable elemental family control in crystal generation.

\section{Preliminaries}
\label{sec:preliminaries}

\begin{figure*}[!t]
    \centering
    \includegraphics[width=\textwidth]{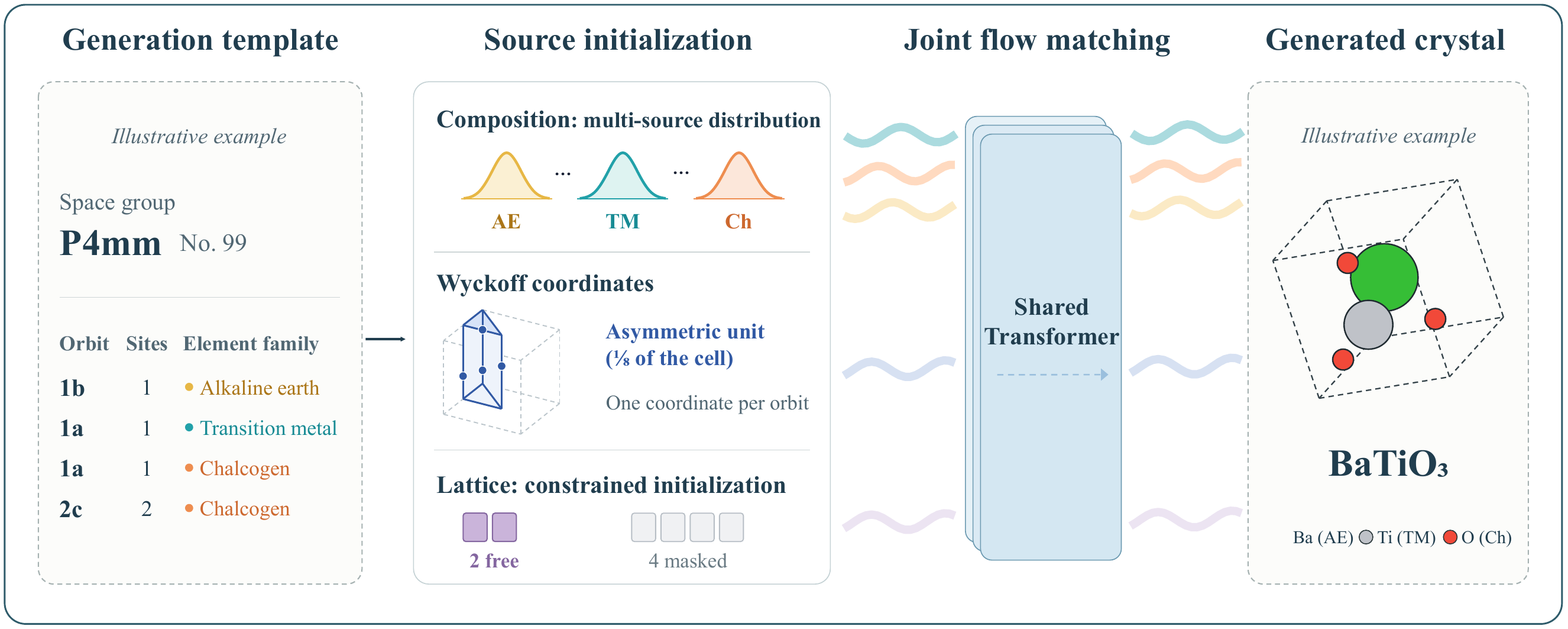}
\caption{\textbf{Overview of FamilySpaceV2.}
Given a generation template specifying the space group, Wyckoff positions, and elemental family of each orbit, FamilySpaceV2 initializes atomic species representations from the corresponding Gaussian components, coordinates according to the Wyckoff positions, and lattice coefficients under the space group constraints. A shared Transformer combined with group averaging jointly models the flows of these three variables, enabling simultaneous control of elemental family composition and crystallographic symmetry. BaTiO$_3$ is shown as an illustrative example.}
    \label{fig:familyspace_overview}
\end{figure*}

\textbf{Crystal Representation.}
A crystal with $N$ atoms in a unit cell is represented as $\mathcal{M}=(\mathbf{Z},\mathbf{X},\mathbf{L})$, where $\mathbf{Z}=(z_1,\ldots,z_N)$ specifies the atomic species, $\mathbf{X}\in[0,1)^{N\times3}$ contains the fractional coordinates, and $\mathbf{L}\in\mathbb{R}^{3\times3}$ is the lattice matrix. Here, $z_i\in\mathcal{Z}$ denotes the atomic species at site $i$. The fractional coordinate $\mathbf{x}\in\mathbb{R}^3$ corresponds to the Cartesian coordinate $\mathbf{L}^{\top}\mathbf{x}$.

\textbf{Space Group and Wyckoff Positions.}
The space group describes the symmetry transformations that leave a crystal unchanged, including translations, rotations, reflections, and their combinations. In 3D space, there are 230 space group types, each imposing constraints on the lattice geometry and atomic arrangement. Due to periodicity, these transformations induce a finite set of distinct operations on the unit cell, denoted by $\overline{G}$. In fractional coordinates, each operation $g\in\overline{G}$ acts as $g\cdot\mathbf{x}=(\mathbf{M}_g\mathbf{x} +\boldsymbol{\tau}_g)\bmod 1$, where $\mathbf{M}_g\in\mathbb{Z}^{3\times3}$ is the linear part of the operation (corresponding to an orthogonal matrix in Cartesian coordinates), and $\boldsymbol{\tau}_g\in\mathbb{R}^3$ is a translation vector.

Atomic sites related by space group symmetry operations are symmetry-equivalent and form a Wyckoff orbit. In an ordered crystal, all sites within the same orbit are occupied by the same atomic species. A Wyckoff position describes a class of orbits with equivalent site symmetries, specifying their multiplicity and positional constraints. An asymmetric unit is a fundamental region from which the entire crystal structure can be reconstructed through space group symmetry operations. Accordingly, a crystal can be represented by its symmetry-independent atomic sites, with one representative site for each occupied Wyckoff orbit~\cite{hahn1983international}.

Let $\mathcal{W}=(w_1,\ldots,w_O)$ be an ordered list of Wyckoff positions assigned to the $O$ occupied orbits. Each orbit $o$ has multiplicity $m_o$, contains atoms of the same species $z_o\in\mathcal{Z}$, and is parameterized by a coordinate vector $\mathbf{q}_o\in\mathbb{R}^3$. The fractional coordinate of the $j$-th atom in orbit $o$ is given by
\begin{equation}
    \mathbf{x}_{o,j}
    =
    \left(
    \mathbf{A}_{o,j}\mathbf{q}_o+\mathbf{b}_{o,j}
    \right)\bmod 1,
    \qquad j=1,\ldots,m_o,
    \label{eq:wyckoff_expand}
\end{equation}
where $\mathbf{A}_{o,j}\in\mathbb{Z}^{3\times3}$ and $\mathbf{b}_{o,j}\in\mathbb{R}^{3}$ define affine maps derived from the space group symmetry operations and the positional constraints of Wyckoff position $w_o$.
The total number of atomic sites is $N=\sum_{o=1}^{O}m_o$.

\textbf{Flow Matching.}
Flow matching~\cite{lipman2023flow,miller2024flowmm} learns a time-dependent vector field that transports samples from a source distribution $p_0$ to a target distribution $p_1$. Given a source sample $\mathbf{y}_0\sim p_0$ and a paired target sample $\mathbf{y}_1\sim p_1$, a linear interpolation path in a continuous representation space is defined as
\begin{equation}
    \mathbf{y}_t
    =
    (1-t)\mathbf{y}_0+t\mathbf{y}_1,
    \qquad t\sim\mathcal{U}(0,1),
    \label{eq:fm_path}
\end{equation}
with target velocity $\mathbf{u}_t=d\mathbf{y}_t/dt=\mathbf{y}_1-\mathbf{y}_0$. A neural vector field $\mathbf{v}_{\theta}(\mathbf{y}_t,t)$ is trained to predict this velocity by minimizing
\begin{equation}
    \mathcal{L}_{\mathrm{FM}}
    =
    \mathbb{E}_{t,\mathbf{y}_0,\mathbf{y}_1}
    \left[
    \left\|
    \mathbf{v}_{\theta}(\mathbf{y}_t,t)
    -
    \mathbf{u}_t
    \right\|_2^2
    \right].
    \label{eq:fm_loss}
\end{equation}
After training, new samples are generated by integrating $d\mathbf{y}_t/dt=\mathbf{v}_{\theta}(\mathbf{y}_t,t)$ from $t=0$ to $t=1$. 
   

\section{FamilySpaceV2}
\label{sec:method}

In this section, we introduce a flow matching framework for jointly controlling the elemental family composition and crystallographic symmetry of generated crystals. 
We first introduce the elemental composition control mechanism in Section~\ref{sec:family_condition}, followed by the crystal structure control method in Section~\ref{sec:structure_control}, and finally describe the training and inference procedures in Section~\ref{sec:training_generation}.

\subsection{Elemental Composition Control}
\label{sec:family_condition}

FamilySpace~\citep{hua2026familyspace} observes that atom-wise latent representations learned by a variational autoencoder (VAE) exhibit a meaningful chemical organization. Specifically, nearby latent representations typically correspond to atoms from the same elemental
family, while representations from different families tend to occupy distinct regions of the latent space. This phenomenon is referred to as \textit{emergent chemical semantics}. By leveraging this organization,
FamilySpace enables elemental family control through source selection in latent flow matching.

To extend composition control beyond latent generative models and facilitate joint composition and structure control, we investigate whether similar chemical organization can also be observed in other crystal
generative models. As shown in Figure~\ref{fig:tsne}, we visualize the continuous atomic species representations of DiffCSP, FlowMM, and Crystalite at the end of generation. Despite differences in model architectures and atomic species modeling approaches, all three models
exhibit similar local organization, with nearby representations typically corresponding to elements of the same family. These observations suggest that elemental family information is also reflected in the atomic species representations of different crystal generative models. Further visualizations and quantitative analyses are provided in Appendix~\ref{app:family_representation_analysis}, and related studies are discussed in Section \ref{sec:related_work}.

\paragraph{Multi-Source Distribution and Flow Matching.}
Motivated by the observations in Figure~\ref{fig:tsne}, we hypothesize that elemental family control can be achieved by learning to transport samples from different source components to regions associated with the corresponding elemental families in the representation space. To this end, we construct a multi-source distribution consisting of Gaussian components associated with different elemental families. During training, samples from each Gaussian component are paired with representations of elements belonging to the corresponding family. The model learns to transport these source samples toward their target representations. During inference, selecting the Gaussian component associated with a desired family provides a means of controlling the elemental families of generated atoms.

Specifically, let $\mathcal{F}:\mathcal{Z}\rightarrow\{1,\ldots,K\}$ map each atomic species to one of $K$ predefined elemental families. We represent each atomic species $z\in\mathcal{Z}$ by a vector $f_\phi(z)\in\mathbb{R}^{d_a}$ using the modeling scheme of Crystalite~\cite{veljkovic2026crystalite}, as detailed in Appendix~\ref{app:element_encoding}.
Let $\mathcal{Z}_{\mathrm{train}}$ denote the set of atomic species observed during training, and $\mathcal{Z}_r=\{z\in\mathcal{Z}_{\mathrm{train}}:\mathcal{F}(z)=r\}$ denote the atomic species belonging to family $r$. For each family observed in the training data, we compute a medoid as the center of its Gaussian source component:
\begin{equation}
    \mathbf{m}_r =
    f_\phi\left(
    \arg\min_{z\in\mathcal{Z}_r}
    \sum_{z'\in\mathcal{Z}_r}
    c_{z'}\|f_\phi(z)-f_\phi(z')\|_2^2
    \right),
    \label{eq:family_medoid}
\end{equation}
where $c_z$ denotes the number of occurrences of atomic species $z$ in the training data. Given an elemental family $r$, the initial atomic species representation is sampled from the corresponding Gaussian component:
\begin{equation}
    \mathbf{a}_0
    =
    \mathbf{m}_r+\sigma\boldsymbol{\epsilon},
    \qquad
    \boldsymbol{\epsilon}\sim\mathcal{N}(\mathbf{0},\mathbf{I}_{d_a}),
    \label{eq:type_source}
\end{equation}
where $\sigma$ is the standard deviation shared by all components.

During training, for an atomic species $z$ in a training crystal, we sample $\mathbf{a}_0$ from the Gaussian component associated with its elemental family $r=\mathcal{F}(z)$ and set the target representation as $\mathbf{a}_1=f_\phi(z)$. Following standard flow matching, we define the interpolation path and target velocity as
\begin{equation}
\begin{aligned}
    \mathbf{a}_t
    &=
    (1-t)\mathbf{a}_0+t\mathbf{a}_1,\\
    \mathbf{u}^{a}
    &=
    \mathbf{a}_1-\mathbf{a}_0,
\end{aligned}
\qquad t\sim\mathcal{U}(0,1).
\label{eq:type_velocity}
\end{equation}
A single flow matching model is trained using source-target pairs from all elemental families. At inference, elemental family control is achieved by selecting the corresponding Gaussian components, without additional conditioning embeddings or model retraining for new combinations of supported elemental families.

\subsection{Crystal Structure Control}
\label{sec:structure_control}


For crystal structure control, we build upon the symmetry-preserving framework of SGFM~\cite{puny2026space}. 
The theoretical basis is summarized in the following theorem.

\begin{theorem}[Symmetry Preservation in Flow Matching]
\label{thm:symmetry_preservation}
Let $G$ be a space group and $\mathcal{W}$ an ordered list of Wyckoff positions. Suppose the initial crystal is $G$-symmetric and constructible from $\mathcal{W}$. If the vector field is equivariant under the space group and permutation group actions ($\overline{G}\times S_N$) and its ODE has a unique flow on $[0,1]$, the flow preserves the prescribed symmetry relations and Wyckoff constructibility for all $t\in[0,1]$, where $S_N$ is the permutation group of $N$ atomic sites~\cite{puny2026space}.
\end{theorem}

Based on Theorem~\ref{thm:symmetry_preservation}, we construct the initial crystal and constrain the vector field according to the prescribed space group and Wyckoff positions. Unlike SGFM, which defines the coordinate flow over all atomic sites, we perform flow matching on the coordinate parameters $\mathbf{q}_o$ of each Wyckoff orbit $o$. The full fractional coordinates are reconstructed at each step through the corresponding affine maps in Eq.~\eqref{eq:wyckoff_expand}.

During training and generation, we apply group averaging to the predicted atomic coordinate velocities and project the resulting velocities onto the coordinate parameter space of each Wyckoff orbit. For the lattice, we adopt the space group constrained parameterization of SGFM and restrict the predicted velocities to the allowed lattice degrees of freedom. Atomic species representations are shared by all symmetry-equivalent sites within each orbit.

Together, these operations preserve the prescribed crystallographic symmetry throughout the flow, up to numerical precision. Note that a generated crystal may exhibit additional symmetry beyond the prescribed symmetry operations, resulting in a detected space group different from the target one. Further details are provided in Appendix~\ref{app:sgfm_geometry}.

\begin{table*}[t]
    \caption{
    Crystal generation results on MP-20. The best results are highlighted in bold, while the second-best results are underlined.
    }
    \label{tab:mp20_stability}
    \centering
    \small
    \setlength{\tabcolsep}{5.0pt}
    \renewcommand{\arraystretch}{1.08}

    \resizebox{\textwidth}{!}{%
    \begin{tabular}{lcccccccc}
        \toprule

        \multirow{2}{*}{Method}
        & \multirow{2}{*}{Valid (\%) $\uparrow$}
        & \multicolumn{3}{c}{Uniqueness / novelty (\%) $\uparrow$}
        & \multicolumn{2}{c}{Stability (\%) $\uparrow$}
        & \multicolumn{2}{c}{Metastability (\%) $\uparrow$} \\

        \cmidrule(lr){3-5}
        \cmidrule(lr){6-7}
        \cmidrule(lr){8-9}

        &
        & U
        & N
        & UN
        & S
        & SUN
        & MS
        & MSUN \\

        \midrule

        DiffCSP~\citep{jiao2023diffcsp}
        & 82.49
        & 96.54
        & 71.10
        & 70.79
        & 5.76
        & 1.55
        & 43.56
        & 18.66 \\

        FlowMM~\citep{miller2024flowmm}
        & 82.14
        & 97.86
        & 72.34
        & 72.20
        & 4.91
        & 1.40
        & 39.43
        & 15.80 \\

        DiffCSP++~\citep{jiao2024diffcsppp}
        & 84.09
        & 97.77
        & 72.31
        & 71.95
        & 4.93
        & 1.37
        & 38.36
        & 12.68 \\

        MatterGen~\citep{zeni2025generative}
        & 83.58
        & \textbf{97.92}
        & 74.96
        & \underline{74.68}
        & 4.96
        & 1.80
        & 44.74
        & 23.23 \\

        ADiT~\citep{joshi2025allatom}
        & 90.24
        & 83.90
        & 31.72
        & 30.81
        & \underline{11.03}
        & 1.68
        & \textbf{77.91}
        & 13.39 \\

        SymmCD~\citep{levy2025symmcd}
        & 84.60
        & \underline{97.87}
        & 73.19
        & 72.79
        & 4.84
        & 1.53
        & 34.09
        & 10.90 \\

        SGEquiDiff~\citep{chang2026space}
        & 85.42
        & 96.56
        & 63.68
        & 63.36
        & 6.52
        & 1.46
        & 44.77
        & 12.36 \\


        Chemeleon~\citep{park2025exploration}
        & 83.62 & 97.15 & 70.32 & 69.71
        & 5.55 & 1.62 & 49.95 & 21.82 \\

        Chemeleon2~\citep{park2026guiding}
        & 88.77 & 75.43 & 59.14 & 50.43
        & \textbf{11.20} & 2.19 & 70.68 & 28.51 \\

        Crystalite~\citep{veljkovic2026crystalite}
        & 85.39
        & 93.65
        & 49.05
        & 48.30
        & 10.02
        & 2.13
        & 71.58
        & 20.85 \\

        SGFM~\citep{puny2026space}
        & 87.40
        & 94.58
        & 48.63
        & 47.84
        & 9.49
        & 1.69
        & 64.85
        & 14.98 \\

        FamilySpace~\citep{hua2026familyspace}
        & 89.48
        & 97.14
        & 69.63
        & 69.53
        & 6.26
        & 1.38
        & 42.99
        & 15.31 \\

        FamilySpace (RE--Halogen 1:3)
        & \underline{91.22}
        & 64.53
        & \underline{92.58}
        & 63.00
        & 7.87
        & \underline{4.97}
        & 70.36
        & \underline{41.50} \\

        \midrule

        \rowcolor{gray!15}
        FamilySpaceV2
        & 87.50
        & 96.58
        & 60.24
        & 59.80
        & 8.98
        & 2.68
        & 61.35
        & 21.16 \\

        \rowcolor{gray!15}
        FamilySpaceV2 (RE--Halogen 1:3)
        & \textbf{97.11}
        & 76.97
        & \textbf{98.36}
        & \textbf{76.55}
        & 10.47
        & \textbf{7.73}
        & \underline{76.31}
        & \textbf{55.10} \\

        \bottomrule
    \end{tabular}%
    }
\end{table*}

\subsection{Training and Inference}
\label{sec:training_generation}

\paragraph{Joint flow matching.}
To combine elemental composition control and crystal structure control within a single flow matching framework, we define a generation template as
\begin{equation}
    \mathcal{T}=(G,\mathcal{W},\mathbf{f}),
    \label{eq:template}
\end{equation}
where $G$ is the target space group, $\mathcal{W}$ is the ordered list of Wyckoff positions, and $\mathbf{f}=(f_1,\ldots,f_O)$ assigns an elemental family to each Wyckoff orbit. During training, the family label of each orbit is determined by its atomic species as $f_o=\mathcal{F}(z_o)$. During inference, these labels are specified by the generation template.
Since each Wyckoff orbit $o$ contains $m_o$ symmetry-equivalent atomic sites, the target number of atoms belonging to elemental family $r$ is given by $n_r(\mathcal{T})= \sum_{o=1}^{O}m_o\,\mathbb{I}[f_o=r]$,
where $\mathbb{I}[\cdot]$ is the indicator function. 

Given a template $\mathcal{T}$, the crystal state at time $t$ is denoted as
\begin{equation}
    \mathbf{y}_t=(\mathbf{H}_t,\mathbf{Q}_t,\mathbf{k}_t),
    \label{eq:joint_state}
\end{equation}
where $\mathbf{H}_t=(\mathbf{a}_{t,o})_{o=1}^{O}
\in\mathbb{R}^{O\times d_a}$ contains the atomic species representations, $\mathbf{Q}_t=(\mathbf{q}_{t,o})_{o=1}^{O}
\in\mathbb{R}^{O\times3}$ contains the coordinate parameters of the Wyckoff orbits, and $\mathbf{k}_t\in\mathbb{R}^{6}$ contains the masked lattice coefficients.

For each training crystal, we construct the initial state $\mathbf{y}_0$ according to its generation template and obtain the target state $\mathbf{y}_1$ from the crystal structure. The atomic species flow follows Eq.~\eqref{eq:type_velocity}, while the coordinate and lattice flows follow the formulation described in Appendix~\ref{app:sgfm_geometry}. A common time $t\sim\mathcal{U}(0,1)$ is sampled for all three variables.

At each time $t$, the atomic species representations are shared across the sites within each orbit, and the coordinate parameters are expanded into full fractional coordinates using Eq.~\eqref{eq:wyckoff_expand}. A shared Transformer~\cite{veljkovic2026crystalite} takes the resulting atomic species representations, fractional coordinates, constrained lattice, and time $t$ as inputs, and predicts their corresponding velocities. The predicted velocities are constrained according to the prescribed crystallographic symmetry, as detailed in Appendix~\ref{app:velocity_projection}.

The model is trained by minimizing the joint flow matching objective
\begin{equation}
    \mathcal{L}
    =
    \lambda_a\mathcal{L}_a
    +
    \lambda_x\mathcal{L}_x
    +
    \lambda_k\mathcal{L}_k,
    \label{eq:total_loss}
\end{equation}
where $\mathcal{L}_a$, $\mathcal{L}_x$, and $\mathcal{L}_k$ measure the mean squared errors between the predicted and target velocities for atomic species representations, fractional coordinates, and lattice coefficients, respectively. Detailed loss definitions and training configurations are provided in Appendix~\ref{app:velocity_projection} and \ref{app:training_details}.

\paragraph{Inference.}
Given a generation template $\mathcal{T}$, we sample the initial atomic species representations from the Gaussian components associated with the specified elemental families using Eq.~\eqref{eq:type_source}, and initialize the coordinate and lattice variables according to the prescribed symmetry constraints. 
We then integrate the learned vector field from $t=0$ to $t=1$.
The generated atomic species representation $\widehat{\mathbf{a}}_{1,o}$ of each orbit is decoded into a discrete atomic species using cosine similarity \cite{veljkovic2026crystalite}:
\begin{equation}
    \widehat{z}_o
    =
    \operatorname{Dec}(\widehat{\mathbf{a}}_{1,o})
    =
    \arg\max_{z\in\mathcal{Z}_{\mathrm{train}}}
    \frac{
    \widehat{\mathbf{a}}_{1,o}^{\top}f_\phi(z)
    }{
    \|\widehat{\mathbf{a}}_{1,o}\|_2
    \|f_\phi(z)\|_2
    },
    \label{eq:type_decode}
\end{equation}
where all atomic species observed during training are considered as decoding candidates, without restricting them to the specified elemental family.
Finally, the atomic species and fractional coordinates of all sites are obtained from their corresponding Wyckoff orbits, and the lattice matrix is reconstructed from the generated lattice coefficients.

\begin{table*}[t]
    \caption{
    Crystal generation results on MPTS-52. The best results are highlighted in bold, while the second-best results are underlined.
    }
    \label{tab:mpts52_stability}
    \centering
    \small
    \setlength{\tabcolsep}{5.0pt}
    \renewcommand{\arraystretch}{1.08}

    \resizebox{\textwidth}{!}{%
    \begin{tabular}{lcccccccc}
        \toprule

        \multirow{2}{*}{Method}
        & \multirow{2}{*}{Valid (\%) $\uparrow$}
        & \multicolumn{3}{c}{Uniqueness / novelty (\%) $\uparrow$}
        & \multicolumn{2}{c}{Stability (\%) $\uparrow$}
        & \multicolumn{2}{c}{Metastability (\%) $\uparrow$} \\

        \cmidrule(lr){3-5}
        \cmidrule(lr){6-7}
        \cmidrule(lr){8-9}

        &
        & U
        & N
        & UN
        & S
        & SUN
        & MS
        & MSUN \\

        \midrule

        ADiT~\citep{joshi2025allatom}
        & 83.82
        & 93.42
        & 55.64
        & 55.15
        & 9.77
        & 2.32
        & 59.21
        & 18.33 \\

        SGEquiDiff~\citep{chang2026space}
        & 80.59
        & \textbf{97.69}
        & 89.07
        & \textbf{88.18}
        & 4.31
        & 2.39
        & 26.13
        & 16.05 \\

        Crystalite~\citep{veljkovic2026crystalite}
        & 74.02
        & 95.60
        & 70.93
        & 70.26
        & 8.42
        & 3.06
        & 53.02
        & 26.54 \\

        FamilySpace~\citep{hua2026familyspace}
        & 78.59
        & \underline{96.75}
        & 84.47
        & \underline{83.73}
        & 5.32
        & 2.11
        & 31.60
        & 17.27 \\

        FamilySpace (RE--Halogen 1:3)
        & \underline{98.11}
        & 69.56
        & \underline{95.22}
        & 69.28
        & 8.97
        & \underline{5.10}
        & \underline{74.55}
        & \underline{46.24} \\

        \midrule

        \rowcolor{gray!15}
        FamilySpaceV2
        & 85.47
        & 95.36
        & 61.10
        & 60.32
        & \underline{11.32}
        & 4.55
        & 64.39
        & 28.99 \\

        \rowcolor{gray!15}
        FamilySpaceV2 (RE--Halogen 1:3)
        & \textbf{100.00}
        & 75.64
        & \textbf{99.97}
        & 75.61
        & \textbf{23.53}
        & \textbf{17.38}
        & \textbf{85.83}
        & \textbf{62.22} \\

        \bottomrule
    \end{tabular}%
    }
\end{table*}

\section{Experiments}
\label{sec:experiment}

\subsection{Experimental Setup}
We evaluate FamilySpaceV2 from two perspectives. First, we assess its ability to generate valid, diverse, and thermodynamically favorable crystals on standard benchmarks. Second, we examine whether the model can generate crystals that satisfy specified elemental family compositions and crystallographic symmetry constraints.

\textbf{Datasets.}
We conduct experiments on two widely used crystal generation benchmarks, MP-20~\citep{xie2022crystal} and MPTS-52~\citep{baird2024matbench}. MP-20 contains crystal structures with no more than 20 atoms per primitive cell, whereas MPTS-52 includes structures with up to 52 atoms per unit cell. We use the established training, validation, and test splits following prior work~\citep{miller2024flowmm}.

\textbf{Baselines.}
On MP-20, we compare FamilySpaceV2 against several representative crystal generative models, including DiffCSP~\citep{jiao2023diffcsp}, FlowMM~\citep{miller2024flowmm}, DiffCSP++~\citep{jiao2024diffcsppp}, MatterGen~\citep{zeni2025generative}, ADiT~\citep{joshi2025allatom}, SymmCD~\citep{levy2025symmcd}, SGEquiDiff~\citep{chang2026space}, 
Crystalite~\citep{veljkovic2026crystalite}, SGFM~\citep{puny2026space},
Chemeleon~\citep{park2025exploration}, Chemeleon2~\citep{park2026guiding}, 
and FamilySpace~\citep{hua2026familyspace}. For MPTS-52, we include ADiT, SGEquiDiff, Crystalite, and FamilySpace as baselines.

\textbf{Implementation.}
FamilySpaceV2 generates crystals from a template $\mathcal{T}=(G,\mathcal{W},\mathbf{f})$. For de novo generation, we evaluate the model using different templates. Following FamilySpace~\citep{hua2026familyspace}, we use \emph{training-template sampling} as the default setting, where 10,000 samples are generated by sampling elemental family compositions and space groups according to their empirical distributions in the training set. In addition, we consider the \emph{RE--Halogen (1:3)} template, which fixes the elemental family ratio and uses a specified space group (see Appendix~\ref{app:generation_benchmark} for details). This template is expected to yield a higher proportion of stable materials~\citep{hua2026familyspace}. For controllable generation, we specify target templates and examine whether the generated crystals satisfy the prescribed composition and symmetry constraints.


\textbf{Evaluation Metrics.}
We assess the generated crystals using validity, diversity, and thermodynamic stability metrics. Validity requires a crystal to satisfy both compositional and structural validity criteria. To measure diversity, we report uniqueness (U), which evaluates whether generated structures are distinct from one another, and novelty (N), which measures whether they differ from structures in the reference database. We also report their intersection, $\mathrm{UN}=\mathrm{U}\cap\mathrm{N}$.

To assess thermodynamic stability, we relax the generated crystals using MatterSim~\citep{yang2024mattersim,zeni2025generative} and calculate their energy above the convex hull, $E_{\mathrm{hull}}$. We classify crystals with $E_{\mathrm{hull}}\leq0~\mathrm{eV/atom}$ as stable (S), and those with $E_{\mathrm{hull}}\leq0.1~\mathrm{eV/atom}$ as metastable or stable (MS). We additionally report $\mathrm{SUN}=\mathrm{S}\cap\mathrm{U}\cap\mathrm{N}$ and $\mathrm{MSUN}=\mathrm{MS}\cap\mathrm{U}\cap\mathrm{N}$ to measure the proportion of generated crystals that satisfy both stability and diversity criteria. Further evaluation details are provided in Appendix~\ref{app:evaluation_details}.

\subsection{De Novo Generation}
\label{sec:De_novo}

We first evaluate the overall generation performance of FamilySpaceV2 on MP-20 and MPTS-52, with the results presented in Tables~\ref{tab:mp20_stability} and~\ref{tab:mpts52_stability}, respectively. Under the default training-template sampling setting, FamilySpaceV2 achieves competitive performance on both datasets. Among the methods evaluated without a fixed elemental family composition, FamilySpaceV2 achieves the highest SUN rate (2.68\%) on MP-20. On MPTS-52, FamilySpaceV2 achieves the best results in validity, S, SUN, MS, and MSUN.
Under the RE--Halogen (1:3) template, FamilySpaceV2 outperforms FamilySpace across all eight metrics on both datasets. 
These results demonstrate the effectiveness of FamilySpaceV2 in generating stable and novel crystals.

\begin{table*}[!t]
    \caption{
Comparison with other controllable crystal generation methods on MP-20.
The best results are highlighted in bold, while the second-best results are underlined.
    }
    \label{tab:mp20_controllable_stability}
    \centering
    \small
    \setlength{\tabcolsep}{5.0pt}
    \renewcommand{\arraystretch}{1.08}

    \resizebox{\textwidth}{!}{%
    \begin{tabular}{lcccccccc}
        \toprule

        \multirow{2}{*}{Method}
        & \multirow{2}{*}{Valid (\%) $\uparrow$}
        & \multicolumn{3}{c}{Uniqueness / novelty (\%) $\uparrow$}
        & \multicolumn{2}{c}{Stability (\%) $\uparrow$}
        & \multicolumn{2}{c}{Metastability (\%) $\uparrow$} \\

        \cmidrule(lr){3-5}
        \cmidrule(lr){6-7}
        \cmidrule(lr){8-9}

        &
        & U
        & N
        & UN
        & S
        & SUN
        & MS
        & MSUN \\

        \midrule

        CrystaLLM~\citep{antunes2024crystal}
        & 85.14
        & 94.60
        & 60.34
        & 60.03
        & \underline{7.65}
        & \underline{1.65}
        & \underline{51.94}
        & \underline{13.81} \\

        CrystalFormer~\citep{cao2025space}
        & \textbf{88.65}
        & \underline{97.40}
        & \textbf{69.34}
        & \textbf{68.84}
        & 6.10
        & 1.60
        & 40.60
        & 11.74 \\

        WyFormer + DiffCSP++~\citep{kazeev2025wyckoff}
        & 82.13
        & \textbf{97.48}
        & \underline{66.82}
        & \underline{66.70}
        & 5.19
        & 0.97
        & 39.80
        & 9.73 \\

        \midrule

        \rowcolor{gray!15}
        FamilySpaceV2
        & \underline{87.50}
        & 96.58
        & 60.24
        & 59.80
        & \textbf{8.98}
        & \textbf{2.68}
        & \textbf{61.35}
        & \textbf{21.16} \\

        \bottomrule
    \end{tabular}%
    }
\end{table*}

\begin{table}[!t]
    \caption{Composition and structure control on MP-20 after MatterSim relaxation (\%). SG, Set, and Joint denote \emph{Space group accuracy}, \emph{Family-set accuracy}, and \emph{Joint accuracy}, respectively. The best results are highlighted in bold, while the second-best results are underlined.}
    \label{tab:mp20_controllable_hits}
    \centering
    \small
    \setlength{\tabcolsep}{3pt}
    \renewcommand{\arraystretch}{1.12}
    \begin{tabular}{lccc}
        \toprule
        Method & SG (\%) $\uparrow$ & Set (\%) $\uparrow$ & Joint (\%) $\uparrow$\\
        \midrule
        CrystaLLM & 86.11 & 96.11 & 85.21\\
        CrystalFormer & 84.13 & \textbf{99.98} & 84.13 \\
        WyFormer + DiffCSP++& \underline{89.41} & 98.25 & \underline{89.41} \\
        \midrule
        \rowcolor{gray!15}
        FamilySpaceV2 & \textbf{93.05} & \underline{99.86} & \textbf{92.99} \\
        \bottomrule
    \end{tabular}
\end{table}

\begin{table}[!t]
    \caption{Comparison with FamilySpace and SGFM on MP-20 before MatterSim relaxation (\%). }
    \label{tab:mp20_familyspace_sgfm}
    \centering
    \small
    \setlength{\tabcolsep}{5pt}
    \renewcommand{\arraystretch}{1.08}
    \begin{tabular}{lcc}
        \toprule
        Method & SG (\%) $\uparrow$ & Set (\%) $\uparrow$ \\
        \midrule
        FamilySpace & -- & 99.93 \\
        SGFM & 99.42 & -- \\
        \midrule
        \rowcolor{gray!15}
        FamilySpaceV2 & 98.71 & 99.86 \\
        \bottomrule
    \end{tabular}
\end{table}

\subsection{Controllable Generation}
\label{sec:controllable_generation}

We evaluate the ability of FamilySpaceV2 to jointly control elemental family composition and crystallographic symmetry on MP-20. We compare our method with CrystaLLM~\citep{antunes2024crystal}, CrystalFormer~\citep{cao2025space}, and WyFormer combined with DiffCSP++~\citep{kazeev2025wyckoff,jiao2024diffcsppp}.
Our comparisons are based on $10{,}000$ generation templates sampled from the training set.
Since these methods support different forms of conditional generation, we adapt their inputs accordingly.
For CrystaLLM, we use the full unit-cell formula and space group of each unrelaxed crystal generated by FamilySpaceV2 as the input prompt.
For CrystalFormer, we specify the target space group and Wyckoff positions and restrict the candidate elements of each orbit to the requested elemental family.
For WyFormer, we specify the target space group and element set and use DiffCSP++ to generate the corresponding crystal geometry.
All baseline models use their released checkpoints without retraining.
We evaluate CrystaLLM against the elemental family set and space group derived from its input prompt, while the other methods are evaluated against the original target templates.
Further experimental details are provided in Appendix~\ref{app:conditional_benchmark}.

\noindent\textbf{Generation performance.}
Table~\ref{tab:mp20_controllable_stability} presents the generation performance of different methods under the specified conditions. FamilySpaceV2 achieves competitive validity, uniqueness, and novelty, while outperforming all compared methods across the four stability-related metrics (S, SUN, MS, and MSUN). In particular, FamilySpaceV2 achieves SUN and MSUN rates of $2.68\%$ and $21.16\%$, respectively. These results demonstrate that FamilySpaceV2 can generate stable and novel crystals under specified composition and structure constraints.

\noindent\textbf{Joint composition and structure control.}
Following FamilySpace~\citep{hua2026familyspace}, we use \emph{Family-set accuracy} to measure how often a crystal contains exactly the requested elemental families. \emph{Space group accuracy} measures how often the detected space group matches the target. \emph{Joint accuracy} requires both conditions to hold for the same crystal (Appendix~\ref{app:control_metrics}). As shown in Table~\ref{tab:mp20_controllable_hits}, FamilySpaceV2 achieves a family-set accuracy of $99.86\%$ and the highest space group accuracy of $93.05\%$ after relaxation, resulting in the highest joint accuracy of $92.99\%$. Although CrystalFormer achieves a slightly higher family-set accuracy ($99.98\%$) by restricting the candidate elements during sampling, FamilySpaceV2 achieves comparable composition control without restricting the candidate elements during decoding. These results demonstrate the effectiveness of FamilySpaceV2 in jointly controlling elemental family composition and crystallographic symmetry. More results are provided in Appendix~\ref{app:additional_control_results}.

\noindent\textbf{Comparison with FamilySpace and SGFM.}
We further compare FamilySpaceV2 with FamilySpace~\citep{hua2026familyspace} and SGFM~\citep{puny2026space}, which focus on composition control and structure control, respectively. For FamilySpace, we provide the same target elemental family compositions and ratios, while for SGFM, we provide the same target space groups and Wyckoff positions without specifying elemental families. As shown in Table~\ref{tab:mp20_familyspace_sgfm}, before relaxation, FamilySpaceV2 achieves a family-set accuracy of $99.86\%$, comparable to that of FamilySpace ($99.93\%$), and a space group accuracy of $98.71\%$, close to that of SGFM ($99.42\%$). These results show that FamilySpaceV2 maintains high accuracy in both composition and structure control within a single generative framework. Sampling settings are given in Appendix~\ref{app:conditional_benchmark}.


\section{Conclusion}
In this work, we proposed FamilySpaceV2, a flow matching framework for jointly controlling elemental family composition and crystallographic symmetry. By constructing a multi-source distribution associated with different elemental families and incorporating space group and Wyckoff constraints into the generation process, FamilySpaceV2 enables the exploration of chemical compositions under prescribed structural constraints without fixing individual atomic species or retraining the model for each template. Experiments on MP-20 and MPTS-52 demonstrate competitive generation performance, while comparisons with existing controllable generative models show that FamilySpaceV2 achieves high accuracy in both composition and structure control. 
These results suggest that joint control provides a promising approach to exploring specific regions of crystalline material space. 






\section*{AI Use Statement}
In this work, we used AI tools to assist with language polishing, experimental code development, and literature search. All AI-assisted text was reviewed by the authors. All AI-assisted code was tested and verified to work as expected. Relevant literature identified through AI-assisted searches was verified against the original sources.

\section*{Impact Statement}
This paper presents work whose goal is to advance the field of Machine
Learning. There are many potential societal consequences of our work, none
of which we feel must be specifically highlighted here.


\bibliography{main}
\bibliographystyle{icml2027}


\newpage
\appendix
\onecolumn
\section{Appendix}
\subsection{Elemental Family Definitions and Representations}
\label{app:elements}

\subsubsection{Elemental Family Definitions}
\label{app:family_definition}
\label{app:families}

Table~\ref{tab:element_families} assigns each element with atomic number $1\leq Z\leq94$ to one of ten families. We use the same assignments during training and generation. In particular, we group hydrogen with the alkali metals, yttrium with the transition metals, and the lanthanides and actinides together under the label \emph{Rare earth}.

\begin{table}[h]
    \caption{Elemental family definitions used in FamilySpaceV2 for atomic numbers $1\leq Z\leq94$.}
    \label{tab:element_families}
    \centering
    \small
    \setlength{\tabcolsep}{5pt}
    \renewcommand{\arraystretch}{1.08}
    \begin{tabularx}{\linewidth}{@{}lX@{}}
        \toprule
        Family & Elements \\
        \midrule
        Alkali & H, Li, Na, K, Rb, Cs, Fr \\
        Alkaline earth (AE) & Be, Mg, Ca, Sr, Ba, Ra \\
        Boron group & B, Al, Ga, In, Tl \\
        Carbon group & C, Si, Ge, Sn, Pb \\
        Pnictogens (Pn) & N, P, As, Sb, Bi \\
        Chalcogens (Ch) & O, S, Se, Te, Po \\
        Halogen & F, Cl, Br, I, At \\
        Noble gas & He, Ne, Ar, Kr, Xe, Rn \\
        Transition metal (TM) & Sc, Ti, V, Cr, Mn, Fe, Co, Ni, Cu, Zn, Y, Zr, Nb, Mo, Tc, Ru, Rh, Pd, Ag, Cd, Hf, Ta, W, Re, Os, Ir, Pt, Au, Hg \\
        Rare earth (RE) & La, Ce, Pr, Nd, Pm, Sm, Eu, Gd, Tb, Dy, Ho, Er, Tm, Yb, Lu, Ac, Th, Pa, U, Np, Pu \\
        \bottomrule
    \end{tabularx}
\end{table}

\subsubsection{Continuous Element Representations}
\label{app:element_encoding}

Following the Subatomic Tokenization of Crystalite~\citep{veljkovic2026crystalite}, we construct a descriptor for each supported element using its period, group, block ($s$, $p$, $d$, $f$), and ground-state valence-shell occupancies $(n_s/2,n_p/6,n_d/10,n_f/14)$. Period, group, and block are encoded as one-hot vectors of dimensions $7$, $19$, and $4$, respectively, with group $0$ reserved for $f$-block elements. Together with the four normalized valence-shell occupancies, this yields a 34-dimensional descriptor. We standardize each coordinate across the supported elements and rescale each feature group by the inverse square root of its dimensionality. We then apply principal component analysis (PCA) to the balanced descriptors, followed by $\ell_2$-normalization, to obtain continuous element representations of dimension $d_a=16$.

The encoding function $f_\phi$ is fixed throughout training and generation. The element vocabulary, element frequencies, and family medoids are determined from the training set. In Eq.~\eqref{eq:family_medoid}, $c_z$ denotes the number of occurrences of atomic species $z$ in the original training structures before conversion to symmetry-standardized conventional cells. Both medoid selection and atomic species decoding are restricted to elements observed during training. Unlike FamilySpace, which constructs its source distribution from learned VAE representations, FamilySpaceV2 directly uses fixed, chemically structured element representations.

\subsubsection{Nearest Neighbors in the Element Representation Space}
\label{app:family_representation_analysis}

\noindent\textbf{Local structure of the atomic species representation space.}
To complement Figure~\ref{fig:tsne}, we examine how often neighboring atoms in the representation space belong to the same elemental family.
We use DiffCSP, FlowMM, and Crystalite trained on MP-20.
For each model, we analyze all atoms in $10{,}000$ unconditionally generated crystals, yielding $104{,}745$, $103{,}833$, and $104{,}359$ atoms, respectively.

\begin{table}[h]
    \caption{\textbf{Family agreement among nearest neighbors in the atomic species representation space.}
    Each entry reports Family 1-NN / Family 5-NN (\%) for crystals generated by a model trained on MP-20.
    The last row restricts the search to atoms of other elements in other crystals.}
    \label{tab:family_representation_knn}
    \centering
    \small
    \setlength{\tabcolsep}{5pt}
    \renewcommand{\arraystretch}{1.12}
    \resizebox{\linewidth}{!}{%
    \begin{tabular}{llccc}
        \toprule
        Features & Excluded atoms & DiffCSP & FlowMM & Crystalite \\
        \midrule
        Standardized & Query atom only& 99.9714 / 99.9504 & 99.9990 / 99.9846 & 99.9990 / 99.9981 \\
        Standardized & Same crystal & 99.9666 / 99.9389 & 99.9990 / 99.9846 & 99.9990 / 99.9981 \\
        Raw          & Query atom only& 99.9866 / 99.9656 & 99.9990 / 99.9817 & 99.9981 / 99.9981 \\
        Raw          & Same crystal & 99.9866 / 99.9532 & 99.9990 / 99.9817 & 99.9981 / 99.9981 \\
        \midrule
        Standardized & Same crystal or same element & 28.06 / 27.42 & 28.36 / 9.06 & 98.94 / 98.93 \\
        \bottomrule
    \end{tabular}%
    }
\end{table}

We extract the continuous representation of each atom immediately before decoding.
This gives a $100$-dimensional vector for DiffCSP, a $7$-dimensional vector of analog bits for FlowMM, and a $16$-dimensional vector for Crystalite EDM.
For each model, we standardize each dimension across all generated atoms and perform an exact nearest-neighbor search using Euclidean distance in the full representation space.

Following FamilySpace~\citep{hua2026familyspace}, we report \emph{Family 1-NN} and \emph{Family 5-NN}.
Family 1-NN measures how often the nearest neighbor of an atom belongs to the same elemental family.
Family 5-NN requires all five nearest neighbors to belong to that family.
For atom $i$, let $\widehat z_i$ denote its decoded species, $f_i=\mathcal{F}(\widehat z_i)$ its elemental family (Appendix~\ref{app:family_definition}), and $c_i$ the index of its crystal.
Let $\mathcal{N}_k(i;\mathcal{C})$ denote the $k$ nearest neighbors of atom $i$ among the candidates in $\mathcal{C}(i)$.
We compute family $k$-NN accuracy over all $M$ atoms as
\begin{equation}
    A_k(\mathcal{C}) =
    \frac{1}{M}\sum_{i=1}^{M}
    \prod_{j\in\mathcal{N}_k(i;\mathcal{C})}
    \mathbb{I}[f_j=f_i],
    \qquad k\in\{1,5\}.
    \label{eq:family_knn}
\end{equation}
We report $A_k$ as a percentage.

Under the standard protocol, we exclude only the query atom.
As shown in Table~\ref{tab:family_representation_knn}, both Family 1-NN and Family 5-NN exceed $99.9\%$ for all three models.
Both accuracies remain above $99.9\%$ when we exclude all atoms from the query crystal.
We obtain similar results with the original, unstandardized representations.

To examine whether this agreement extends across elements, we further exclude all atoms of the query element.
Under this cross-element protocol, we use standardized representations and restrict the search to
$\mathcal{C}_{\mathrm{cross}}(i)=\{j:c_j\neq c_i,\ \widehat z_j\neq\widehat z_i\}$.
Family 5-NN falls to $27.42\%$ for DiffCSP and $9.06\%$ for FlowMM, but remains at $98.93\%$ for Crystalite.
These results suggest that much of the agreement observed for DiffCSP and FlowMM reflects clustering of atoms of the same element.
In Crystalite, atoms of different elements within the same family also tend to lie close together.
This observation is consistent with the use of period, group, block, and valence-shell occupancies in Crystalite's element representations.

\begin{figure}[h]
    \centering
    \includegraphics[width=\linewidth]{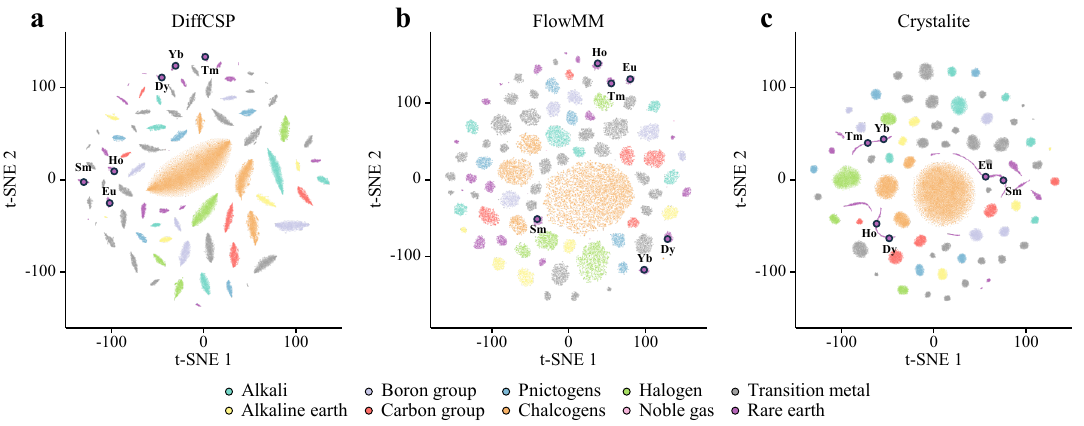}
    \caption{\textbf{Rare-earth elements in the atomic species representation space.}
    We show t-SNE projections of the continuous atomic species representations immediately before decoding for (a) DiffCSP, (b) FlowMM, and (c) Crystalite.
    Each point represents an atom and is colored by the elemental family of its decoded species.
    We label the same six rare-earth elements in each panel to compare their local neighborhoods across models.}
    \label{fig:tsne_rare_earth}
\end{figure}

The t-SNE projections in Figure~\ref{fig:tsne_rare_earth} illustrate these differences for six rare-earth elements.
For example, Ho and Dy lie in separate clusters in DiffCSP and FlowMM but appear close together in Crystalite.
In the Crystalite projection, Tm and Yb also lie close together, as do Eu and Sm.
The three pairs nevertheless occupy distinct regions of the projection.

\noindent\textbf{Implications for elemental family control.}
FamilySpaceV2 can satisfy a family constraint even when elements within that family form separate clusters.
For example, any of the six elements labeled in Figure~\ref{fig:tsne_rare_earth} satisfies the family constraint for a Wyckoff orbit assigned to the rare-earth family.

Let $\mathcal{Z}_r$ denote the elements of family $r$ observed during training and $\mathbf{h}$ the normalized atomic species representation generated for a Wyckoff orbit.
Since the element representations $f_\phi(z)$ have unit norm, the cosine decoder in FamilySpaceV2 selects the element closest to $\mathbf{h}$ in Euclidean distance.
The distance from $\mathbf{h}$ to the nearest element of family $r$ is
\begin{equation}
    d_r(\mathbf{h})=\min_{z\in\mathcal{Z}_r}
    \|\mathbf{h}-f_\phi(z)\|_2 .
    \label{eq:family_prototype_distance}
\end{equation}
The orbit decodes to an element of family $r$ whenever $d_r(\mathbf{h})<d_s(\mathbf{h})$ for every other family $s$ observed during training.

Let $\mathcal{D}_z$ denote the region of the representation space that decodes to element $z$.
The target region for family $r$ is the union of these regions over $z\in\mathcal{Z}_r$.
With a fixed rule for breaking ties, each representation decodes to a single element, and each element belongs to a single family.
The decoding regions of different families are therefore disjoint.
If $P_r$ denotes the distribution of normalized representations generated for orbits assigned to family $r$, the probability of satisfying the family constraint is
\begin{equation}
    P_r\!\left(\bigcup_{z\in\mathcal{Z}_r}\mathcal{D}_z\right)
    =\sum_{z\in\mathcal{Z}_r}P_r(\mathcal{D}_z).
    \label{eq:family_decoding_probability}
\end{equation}
Only the total probability assigned to the requested family matters for this constraint.
As long as the learned flow maps each orbit into its target region, the generated crystal preserves the requested family composition.
We therefore evaluate family control directly by comparing the requested and generated family compositions.

\subsection{Crystal Geometry under Space Group Constraints}
\label{app:sgfm_geometry}

The Transformer predicts velocities at individual atomic sites, but the sites in a Wyckoff orbit cannot move independently. FamilySpaceV2 therefore evolves one set of coordinate parameters $\mathbf{q}_{t,o}$ and one species representation $\mathbf{a}_{t,o}$ per orbit $o$, together with the lattice coefficients $\mathbf{k}_t$ of the unit cell. At each step, we reconstruct the full crystal, evaluate the Transformer, and convert its predictions into velocities for these variables.

\subsubsection{Fractional Coordinate Flow}
\label{app:coordinate_flow}

SGFM~\citep{puny2026space} defines the conditional flow on the fractional coordinates of all atomic sites using the logarithmic map on the flat torus. In FamilySpaceV2, we instead define the conditional flow on the positional parameters of each Wyckoff orbit. The affine maps in Eq.~\eqref{eq:wyckoff_expand} then determine the paths of all sites in that orbit.

\paragraph{Noise prior.}
As in SGFM~\citep{puny2026space}, we sample one point independently for each occupied Wyckoff orbit:
\begin{equation}
    \mathbf{q}_{0,o}\sim\mathcal{U}([0,1)^3).
\end{equation}
For an orbit of multiplicity $m_o$, we apply the $m_o$ affine maps of its Wyckoff position to this point. Although $\mathbf{q}_{0,o}$ has three components, a special Wyckoff position may have fewer than three independent positional parameters. We use PyXtal to extract the reference parameters $\mathbf{q}^{\mathrm{ref}}_o$ from the standardized training crystal. We use the same affine maps and site ordering at both endpoints so that each symmetry operation induces the same site permutation.

\paragraph{Conditional flow on Wyckoff orbit parameters.}
A target site can be represented by any of its periodic images. Choosing these images independently for different sites need not give a consistent path for their shared parameters. Instead, we shift the target parameters of the entire orbit by one integer vector $\mathbf{s}\in\mathbb{Z}^3$. Since each $\mathbf{A}_{o,j}$ has integer entries, this changes the position of site $j$ by an integer translation $\mathbf{A}_{o,j}\mathbf{s}$ and leaves its fractional coordinates unchanged modulo one.

Let $\mathbf{d}_o=\mathbf{q}^{\mathrm{ref}}_o-\mathbf{q}_{0,o}$. We search over the 27 integer shifts centered at $-\operatorname{round}(\mathbf{d}_o)$:
\begin{equation}
    \mathcal{S}_o=
    -\operatorname{round}(\mathbf{d}_o)
    +\{-1,0,1\}^3.
    \label{eq:valid_shifts}
\end{equation}
Among these candidates, we choose the shift that minimizes the sum of squared displacements in fractional coordinates over all sites in the orbit:
\begin{equation}
\begin{aligned}
    \mathbf{s}_o^*
    &=
    \arg\min_{\mathbf{s}\in\mathcal{S}_o}
    \sum_{j=1}^{m_o}
    \|\mathbf{A}_{o,j}(\mathbf{d}_o+\mathbf{s})\|_2^2,\\
    \Delta\mathbf{q}_o
    &=
    \mathbf{d}_o+\mathbf{s}_o^*.
\end{aligned}
\label{eq:q_displacement}
\end{equation}

We interpolate linearly between the initial coordinates and the shifted target. The path and its velocity are
\begin{equation}
    \mathbf{q}_{t,o}
    =
    \mathbf{q}_{0,o}+t\Delta\mathbf{q}_o,
    \qquad
    \mathbf{u}^q_o=\Delta\mathbf{q}_o.
    \label{eq:q_path}
\end{equation}
At each time $t$, the fractional coordinates are reconstructed as
\begin{equation}
    \mathbf{x}_{t,o,j}
    =
    (\mathbf{A}_{o,j}\mathbf{q}_{t,o}
    +\mathbf{b}_{o,j})\bmod 1.
\end{equation}
We keep $\mathbf{q}_{t,o}$ unwrapped during interpolation and integration. Only the fractional coordinates passed to the Transformer are wrapped into $[0,1)^3$. The target velocity at site $j$ is
\begin{equation}
    \mathbf{u}^x_{o,j}
    =
    \mathbf{A}_{o,j}\mathbf{u}^q_o.
    \label{eq:expanded_coord_velocity}
\end{equation}
The endpoint $\mathbf{q}_{1,o}=\mathbf{q}^{\mathrm{ref}}_o+\mathbf{s}_o^*$ gives the same sites as the reference crystal under periodic boundary conditions: each $\mathbf{A}_i$ has integer entries, so $\mathbf{A}_i\mathbf{s}_o^*$ is an integer translation in fractional coordinates.

\subsubsection{Lattice Flow under Space Group Constraints}
\label{app:lattice_flow}

\paragraph{Lattice representation.}
Following DiffCSP++~\citep{jiao2024diffcsppp} and SGFM~\citep{puny2026space}, we represent the shape and size of a unit cell by six coefficients. With the lattice vectors as rows, any nonsingular lattice matrix can be written as $\mathbf{L}=\exp(\mathbf{S})\mathbf{R}$, where $\mathbf{S}$ is symmetric and $\mathbf{R}$ is orthogonal. The factor $\mathbf{R}$ leaves all lattice lengths and angles unchanged. We therefore model $\mathbf{S}$ and reconstruct the lattice as $\exp(\mathbf{S})$.

We expand $\mathbf{S}$ in a basis of six symmetric matrices:
\begin{equation}
    \mathbf{S}=\sum_{j=1}^{6} k_j\mathbf{B}_j,
    \qquad
    \mathbf{L}(\mathbf{k})=\exp\left(\sum_{j=1}^{6} k_j\mathbf{B}_j\right).
    \label{eq:lattice_matrix}
\end{equation}
Here $\mathbf{k}=(k_1,\ldots,k_6)$ is the vector of lattice coefficients. We use the symmetric basis matrices of DiffCSP++~\citep{jiao2024diffcsppp}, normalized to unit Frobenius norm:
\begin{equation}
\begin{aligned}
\mathbf{B}_1
&=
\frac{1}{\sqrt{2}}
\begin{pmatrix}
0&1&0\\
1&0&0\\
0&0&0
\end{pmatrix},
&
\mathbf{B}_2
&=
\frac{1}{\sqrt{2}}
\begin{pmatrix}
0&0&1\\
0&0&0\\
1&0&0
\end{pmatrix},
&
\mathbf{B}_3
&=
\frac{1}{\sqrt{2}}
\begin{pmatrix}
0&0&0\\
0&0&1\\
0&1&0
\end{pmatrix},
\\[4pt]
\mathbf{B}_4
&=
\frac{1}{\sqrt{2}}
\begin{pmatrix}
1&0&0\\
0&-1&0\\
0&0&0
\end{pmatrix},
&
\mathbf{B}_5
&=
\frac{1}{\sqrt{6}}
\begin{pmatrix}
1&0&0\\
0&1&0\\
0&0&-2
\end{pmatrix},
&
\mathbf{B}_6
&=
\frac{1}{\sqrt{3}}
\begin{pmatrix}
1&0&0\\
0&1&0\\
0&0&1
\end{pmatrix}.
\end{aligned}
\label{eq:lattice_basis}
\end{equation}

\paragraph{Constraints on the lattice coefficients.}
The choice of basis lets us impose the lattice constraints of a space group by fixing individual entries of $\mathbf{k}$. For example, a cubic cell has three equal lengths and three right angles. Setting $k_1=\cdots=k_5=0$ leaves only $k_6$ free, so $\mathbf{L}(\mathbf{k})=\exp(k_6/\sqrt{3})\mathbf{I}$. For a tetragonal cell, we also allow $k_5$ to vary. This lets the third lattice vector change in length relative to the first two without changing the angles.

\begin{table}[!t]
    \caption{Lattice constraints in the basis of Eq.~\eqref{eq:lattice_basis}. Coefficients not listed in the last column are free. We use the unique axis $b$ for monoclinic cells and the hexagonal setting for trigonal cells.}
    \label{tab:lattice_constraints}
    \centering
    \small
    \setlength{\tabcolsep}{5pt}
    \renewcommand{\arraystretch}{1.24}
    \begin{tabular}{lcll}
        \toprule
        Crystal system & Space group no. & Unit cell geometry & Fixed coefficients \\
        \midrule
        Triclinic & 1--2 & Unrestricted & None \\
        Monoclinic & 3--15 & $\alpha=\gamma=90^\circ$ & $k_1=k_3=0$ \\
        Orthorhombic & 16--74 & $\alpha=\beta=\gamma=90^\circ$ & $k_1=k_2=k_3=0$ \\
        Tetragonal & 75--142 & $a=b$, $\alpha=\beta=\gamma=90^\circ$ & $k_1=\cdots=k_4=0$ \\
        Trigonal & 143--167 & $a=b$, $\alpha=\beta=90^\circ$, $\gamma=120^\circ$ & $k_1=-\frac{\sqrt{2}}{4}\log 3$, $k_2=k_3=k_4=0$ \\
        Hexagonal & 168--194 & $a=b$, $\alpha=\beta=90^\circ$, $\gamma=120^\circ$ & $k_1=-\frac{\sqrt{2}}{4}\log 3$, $k_2=k_3=k_4=0$ \\
        Cubic & 195--230 & $a=b=c$, $\alpha=\beta=\gamma=90^\circ$ & $k_1=\cdots=k_5=0$ \\
        \bottomrule
    \end{tabular}
\end{table}

Table~\ref{tab:lattice_constraints} gives the constraints for all seven crystal systems. In the hexagonal setting, the first two lattice vectors form an angle of $120^\circ$ rather than $90^\circ$. This requires a nonzero coefficient for $\mathbf{B}_1$. Since the nonzero entries of our normalized $\mathbf{B}_1$ are $1/\sqrt{2}$ rather than $1$, the corresponding constraint is
\begin{equation}
    S_{12}=\frac{k_1}{\sqrt{2}}=-\frac{\log 3}{4},
    \qquad\text{or equivalently}\qquad
    k_1=-\frac{\sqrt{2}}{4}\log 3.
    \label{eq:lattice_bias}
\end{equation}

\paragraph{Flow matching on the free coefficients.}
We write $k_{t,j}$ for the $j$-th entry of the coefficient vector $\mathbf{k}_t$ at time $t$. Given a training lattice $\mathbf{L}_1$, we obtain the target coefficients by projecting its symmetric matrix onto the orthonormal basis:
\begin{equation}
    \mathbf{S}_1=\tfrac{1}{2}\log(\mathbf{L}_1\mathbf{L}_1^\top),
    \qquad
    k_{1,j}=\langle\mathbf{S}_1,\mathbf{B}_j\rangle_F.
    \label{eq:lattice_encode}
\end{equation}
Here $\log$ is the matrix logarithm and $\langle\cdot,\cdot\rangle_F$ is the Frobenius inner product. We check the fixed coefficients against Table~\ref{tab:lattice_constraints} and set them to their prescribed values.

To sample $\mathbf{k}_0$, we draw each free coefficient independently from $\mathcal{N}(0,1)$ and set the remaining coefficients to the values in the table. Following SGFM~\citep{puny2026space}, we interpolate linearly in coefficient space:
\begin{equation}
    \mathbf{k}_t=(1-t)\mathbf{k}_0+t\mathbf{k}_1,
    \qquad
    \mathbf{u}^k=\mathbf{k}_1-\mathbf{k}_0.
    \label{eq:lattice_path}
\end{equation}
Each fixed coefficient has the same value at both endpoints, so its target velocity is zero. During training and generation, we use a binary mask $\mathbf{m}(G)$ with a one for each free coefficient and a zero for each fixed coefficient. We apply this mask to the predicted velocity so that only the free coefficients change. In the implementation, we store zeros in the fixed entries and restore their prescribed values before each network evaluation and lattice reconstruction.

At each step, the Transformer embeds $\mathbf{k}_t$ as a lattice token. We reconstruct $\mathbf{L}_t$ using Eq.~\eqref{eq:lattice_matrix} and use the logarithms of its lengths and the cosines of its angles $(\log a_t,\log b_t,\log c_t,\cos\alpha_t,\cos\beta_t,\cos\gamma_t)$ to compute the attention bias in Crystalite~\citep{veljkovic2026crystalite}.

\subsubsection{Group Averaging}
\label{app:group_averaging}

\paragraph{Space group equivariance.}
Permutation equivariance alone does not ensure that the predicted velocities respect the space group. Following SGFM~\citep{puny2026space}, we construct a space group equivariant vector field by group averaging. Let $\mathcal{M}$ denote the crystal at time $t$ and $\widetilde{\mathbf{v}}$ the predicted velocities of its fractional coordinates and atomic species representations. We omit $t$ below.

We distinguish the action $g\cdot\mathcal{M}$ on the crystal from the action $g\star\mathbf{v}$ on the velocities. The operation $g=(\mathbf{M}_g,\boldsymbol{\tau}_g)$ acts on fractional coordinates by an affine transformation. Its translation is constant and thus does not contribute to the velocity. Atomic species representations are unchanged by spatial transformations. Hence, at each site $i$,
\[
    g\star(\mathbf{v}_i^x,\mathbf{v}_i^a)
    =(\mathbf{M}_g\mathbf{v}_i^x,\mathbf{v}_i^a).
\]
With this notation, the normalized group average is
\begin{equation}
    \overline{\mathbf{v}}(\mathcal{M})
    = \frac{1}{|\overline{G}|}
    \sum_{g\in\overline{G}}
    g\star\widetilde{\mathbf{v}}(g^{-1}\cdot\mathcal{M}).
    \label{eq:site_group_average}
\end{equation}
The resulting vector field satisfies $\overline{\mathbf{v}}(g\cdot\mathcal{M})=g\star\overline{\mathbf{v}}(\mathcal{M})$. Evaluating the sum directly would require one forward pass per symmetry operation.

\paragraph{Space group operations and site permutations.}
For a crystal that satisfies the prescribed symmetries, applying $g$ to the atomic positions is equivalent to permuting the sites within each Wyckoff orbit. Let $\pi_g(i)$ denote the index of the site to which $g$ maps site $i$, so that
\[
    \mathbf{x}_{\pi_g(i)}
    \equiv \mathbf{M}_g\mathbf{x}_i+\boldsymbol{\tau}_g
    \pmod{1}.
\]
Since $g$ is invertible, $\pi_g$ is a permutation of the $N$ sites. Writing $o(i)$ for the orbit of site $i$, we have $o(\pi_g(i))=o(i)$. All sites in that orbit share the same species representation. We compute the permutations once per template and reuse them throughout the flow (Appendix~\ref{app:symmetry_preservation}).

\paragraph{Efficient implementation of group averaging.}
Following SGFM~\citep{puny2026space}, we use the symmetry of the input crystal to avoid these repeated evaluations. Since $g^{-1}$ maps site $i$ to site $\pi_g^{-1}(i)$, permutation equivariance of the Transformer gives
\begin{equation}
    \widetilde{\mathbf{v}}_i(g^{-1}\cdot\mathcal{M})
    =\widetilde{\mathbf{v}}_{\pi_g^{-1}(i)}(\mathcal{M}).
\end{equation}
We can therefore compute all terms in Eq.~\eqref{eq:site_group_average} from a single forward pass. Applying the velocity transformation defined above gives
\begin{equation}
    \overline{\mathbf{v}}^x_i
    =\frac{1}{|\overline{G}|}\sum_{g\in\overline{G}}
       \mathbf{M}_g\widetilde{\mathbf{v}}^x_{\pi_g^{-1}(i)},
    \qquad
    \overline{\mathbf{v}}^a_i
    =\frac{1}{|\overline{G}|}\sum_{g\in\overline{G}}
       \widetilde{\mathbf{v}}^a_{\pi_g^{-1}(i)}.
    \label{eq:coord_group_average}
\end{equation}

\subsubsection{Velocity Projection and Training Objectives}
\label{app:velocity_projection}

\paragraph{Fractional coordinates.}
Group averaging gives a velocity for each atomic site. Unlike SGFM, which updates the fractional coordinates directly, FamilySpaceV2 updates the shared positional parameters $\mathbf{q}_{t,o}$ of each Wyckoff orbit. We therefore seek a velocity vector $\mathbf{v}^q_o$ whose image under the linear map $\mathbf{A}_{o,j}$ matches the averaged velocity at each site $j$ in the orbit (Eq.~\eqref{eq:expanded_coord_velocity}). We stack the linear maps and the averaged site velocities as follows:
\begin{equation}
    \mathbf{A}_o =
    \begin{pmatrix}
        \mathbf{A}_{o,1}\\ \vdots\\ \mathbf{A}_{o,m_o}
    \end{pmatrix}
    \in\mathbb{R}^{3m_o\times 3},
    \qquad
    \overline{\mathbf{v}}^x_o =
    \begin{pmatrix}
        \overline{\mathbf{v}}^x_{o,1}\\ \vdots\\ \overline{\mathbf{v}}^x_{o,m_o}
    \end{pmatrix}
    \in\mathbb{R}^{3m_o}.
\end{equation}
We solve $\mathbf{A}_o\mathbf{v}^q_o=\overline{\mathbf{v}}^x_o$ in the least-squares sense and use the minimum-norm solution:
\begin{equation}
    \mathbf{v}^q_o=\mathbf{A}_o^\dagger\overline{\mathbf{v}}^x_o,
    \qquad
    \mathbf{v}^x_{o,j}=\mathbf{A}_{o,j}\mathbf{v}^q_o.
    \label{eq:seed_velocity}
\end{equation}
The Moore--Penrose pseudoinverse $\mathbf{A}_o^\dagger$ accommodates Wyckoff positions with fewer than three degrees of freedom. At a position with no free parameters, for example, $\mathbf{A}_o$ is zero and all fractional coordinates in the orbit remain fixed. We compute the loss on the reconstructed site velocities:
\begin{equation}
    \mathcal{L}_x
    =
    \frac{1}{3N}
    \sum_{o=1}^{O}
    \sum_{j=1}^{m_o}
    \|
    \mathbf{v}^x_{o,j}
    -
    \mathbf{u}^x_{o,j}
    \|_2^2.
\end{equation}

\paragraph{Atomic species.}
Every site in an orbit shares the same species representation. Since the symmetry operations map any given site to each site in its orbit equally often, the group average for species is the same at every site in the orbit. Averaging these predictions within the orbit is therefore equivalent to averaging the original predictions directly:
\begin{equation}
    \mathbf{v}^a_o
    =\frac{1}{m_o}\sum_{j=1}^{m_o}\overline{\mathbf{v}}^a_{o,j}
    =\frac{1}{m_o}\sum_{j=1}^{m_o}\widetilde{\mathbf{v}}^a_{o,j}.
    \label{eq:type_orbit_pool}
\end{equation}
We weight each orbit by its multiplicity so that every site contributes equally to the loss:
\begin{equation}
    \mathcal{L}_a=\frac{1}{Nd_a}\sum_{o=1}^{O}m_o
    \|\mathbf{v}^a_o-\mathbf{u}^a_o\|_2^2.
\end{equation}

\paragraph{Lattice parameters.}
The Transformer predicts one lattice velocity $\widetilde{\mathbf{v}}^k$ for the entire crystal. We use the mask from Appendix~\ref{app:lattice_flow} to set the velocities of the fixed coefficients to zero:
\begin{equation}
    \mathbf{v}^k=\widetilde{\mathbf{v}}^k\odot\mathbf{m}(G),
    \qquad
    \mathcal{L}_k=\frac{1}{6}
    \|(\mathbf{v}^k-\mathbf{u}^k)\odot\mathbf{m}(G)\|_2^2,
\end{equation}
where $\odot$ denotes element-wise multiplication. We average each of the three losses over crystals in the batch and combine them as in Eq.~\eqref{eq:total_loss}. During generation, we integrate $\mathbf{v}^q_o$ and $\mathbf{v}^a_o$ for each orbit and $\mathbf{v}^k$ for the lattice.

\subsubsection{Symmetry Preservation}
\label{app:symmetry_preservation}

For each prescribed symmetry operation $g$, we show that the same permutation $\pi_g$ relates the atomic sites at every time $t$. In the terminology of SGFM~\citep{puny2026space}, the crystals along the flow are \emph{mutually $G$-symmetric}. We also show that the fractional coordinates remain constructible from the prescribed Wyckoff positions $\mathcal{W}$.

\paragraph{Fractional coordinates.}
Write $(\mathbf{A}_i,\mathbf{b}_i)$ for the affine map of site $i$ in Eq.~\eqref{eq:wyckoff_expand}. When preparing a template, we verify the following identities for each operation $g\in\overline{G}$ and its site permutation $\pi_g$:
\begin{equation}
\begin{aligned}
    \mathbf{M}_g\mathbf{A}_i
    &=
    \mathbf{A}_{\pi_g(i)},\\
    \mathbf{M}_g\mathbf{b}_i+\boldsymbol{\tau}_g
    &\equiv
    \mathbf{b}_{\pi_g(i)}
    \pmod{1}.
\end{aligned}
\label{eq:affine_compatibility}
\end{equation}
Both sites belong to the same Wyckoff orbit and thus share the coordinate parameters $\mathbf{q}_{t,o(i)}$. Substituting Eq.~\eqref{eq:affine_compatibility} gives
\begin{equation}
\begin{aligned}
    \mathbf{M}_g\mathbf{x}_{t,i}
    +\boldsymbol{\tau}_g
    &\equiv
    \mathbf{M}_g
    (
    \mathbf{A}_i\mathbf{q}_{t,o(i)}
    +\mathbf{b}_i
    )
    +\boldsymbol{\tau}_g\\
    &\equiv
    \mathbf{A}_{\pi_g(i)}
    \mathbf{q}_{t,o(i)}
    +\mathbf{b}_{\pi_g(i)}\\
    &\equiv
    \mathbf{x}_{t,\pi_g(i)}
    \pmod{1}.
\end{aligned}
\label{eq:coordinate_symmetry}
\end{equation}
Because this identity holds for every value of the shared parameters, the permutation $\pi_g$ does not depend on $t$. Since we reconstruct the sites from the same Wyckoff maps at every step, the coordinates are $\mathcal{W}$-constructable in the sense of SGFM. The same argument applies to the velocities: Eq.~\eqref{eq:affine_compatibility} and the shared parameter velocity in Eq.~\eqref{eq:seed_velocity} imply $\mathbf{v}^x_{\pi_g(i)}=\mathbf{M}_g\mathbf{v}^x_i$.

\paragraph{Atomic species.}
All sites in an orbit share one atomic species representation. Permuting these sites leaves the representation unchanged:
\begin{equation}
    \mathbf{a}_{t,\pi_g(i)}
    =
    \mathbf{a}_{t,i}.
\end{equation}
At the end of generation, we decode this representation once and assign the resulting species to every site in the orbit.

\paragraph{Lattice.}
The initial lattice satisfies the constraints in Table~\ref{tab:lattice_constraints}. Since the fixed coefficients have zero velocity, these constraints hold at every integration step. In particular, each prescribed operation preserves the lattice metric tensor $\mathbf{C}_t=\mathbf{L}_t\mathbf{L}_t^\top$:
\begin{equation}
    \mathbf{M}_g^\top
    \mathbf{C}_t
    \mathbf{M}_g
    =
    \mathbf{C}_t
    \qquad\text{for all }g\in\overline{G}.
\end{equation}
Together, these constraints preserve the prescribed symmetry operations throughout generation. They do not exclude additional symmetries, so the detected space group can be a proper supergroup of the target. Subsequent structural relaxation does not enforce the template symmetry.

\subsection{Training and Implementation Details}
\label{app:training_details}

\subsubsection{Template Preparation}
\label{app:template_preparation}
We use PyXtal with a symmetry tolerance of $0.01$ to convert each training structure from its CIF to a standard conventional cell. For each cell, we record the space group and the occupied Wyckoff positions. For each orbit, we store its multiplicity, coordinate parameters, atomic species, and the affine maps in Eq.~\eqref{eq:wyckoff_expand}.

For each symmetry operation, we match the transformed sites to sites in the same orbit under periodic boundary conditions. We verify that the resulting assignment is a permutation, that each $\mathbf{A}_i$ has integer entries, and that the affine maps satisfy Eq.~\eqref{eq:affine_compatibility}. We also verify the lattice constraints, check that each operation preserves the lattice metric tensor, and compare the reconstructed structure with the original crystal.

After these checks, we retain $27{,}109$ of $27{,}136$ training structures in MP-20 and $27{,}367$ of $27{,}380$ in MPTS-52. We keep all sites in each conventional cell, even when the cell contains more atoms than the dataset limit for the original structure.

At inference, we either draw a template from the training set or specify the space group, occupied Wyckoff positions, and elemental family of each orbit. A family ratio alone does not determine the Wyckoff positions. The chosen orbit multiplicities must therefore be consistent with the requested ratio.

\subsubsection{Model Architecture, Training, and Sampling}
\label{app:implementation}
\paragraph{Architecture.}
We use the Crystalite Transformer for both datasets. It has $14$ blocks, a hidden dimension of $512$, and $16$ attention heads with $32$ dimensions per head. The feed-forward layers expand the hidden dimension by a factor of $4$. We disable dropout in both the attention and feed-forward layers.

Each atomic token combines a $16$-dimensional species representation with a Fourier embedding of the fractional coordinates using $32$ frequencies. A multilayer perceptron maps the six lattice coefficients $\mathbf{k}_t$ to a separate token. We condition the Transformer on time $t$. The attention bias depends on the reconstructed lattice and the atomic coordinates. We use $12$ frequencies for the coordinates, $32$ radial basis functions, and a hidden dimension of $256$ for the bias network.

Three output heads predict velocities for the species representations, fractional coordinates, and lattice coefficients. We impose the symmetry constraints on these predictions as described in Appendices~\ref{app:group_averaging} and~\ref{app:velocity_projection}.

\paragraph{Training.}
For each training crystal, we draw a single time $t\sim\mathcal{U}(0,1)$ and use it for all three variables. We minimize the flow matching loss in Eq.~\eqref{eq:total_loss} with the weights in Table~\ref{tab:training_recipes}. We do not add losses for family classification, separation between families, or stability.

\begin{table}[!ht]
    \caption{Training and sampling settings for FamilySpaceV2.}
    \label{tab:training_recipes}
    \centering
    \small
    \begin{tabular}{@{}lcc@{}}
        \toprule
        Setting & MP-20 & MPTS-52 \\
        \midrule
        Completed epochs / optimizer steps & $4{,}000$ / $848{,}000$ & $4{,}000$ / $856{,}000$ \\
        Peak AdamW learning rate & $1.5\!\times\!10^{-4}$ & $1.0\!\times\!10^{-4}$ \\
        Linear warm-up (optimizer steps) & $3{,}000$ & $1{,}000$ \\
        AdamW weight decay & $10^{-5}$ & $0$ \\
        Loss weights $(\lambda_a,\lambda_x,\lambda_k)$ & $(4,150,5)$ & $(16,150,5)$ \\
        Training batch size  & $128$ & $128$\\
        Sampling batch size & $32$ & $16$ \\
        \bottomrule
    \end{tabular}
\end{table}

We train both models from scratch. We increase the learning rate linearly during warm-up and then decrease it according to a cosine schedule. We clip the gradient norm at $1.0$ and maintain an exponential moving average (EMA) of the model weights with decay $0.99999$. For the species representations, we use a Gaussian centered at each family medoid with standard deviation $\sigma=0.1$. 

\paragraph{Sampling.}
We use the EMA weights from the final training epoch and integrate the learned vector field with $100$ steps of Heun's method. At decoding, we consider all elements observed during training, not just those in the requested family (Section~\ref{sec:training_generation}).

\subsection{Evaluation Details}
\label{app:evaluation_details}

\subsubsection{Sampling from Crystal Templates}
\label{app:generation_benchmark}

\paragraph{Templates from the training distribution.}
For each dataset, we generate $10{,}000$ crystals. We allocate samples to space groups in proportion to their frequencies among the training templates. Within each space group, we randomly select training structures and retain their occupied Wyckoff positions, including the elemental family assigned to each orbit.

\paragraph{RE--Halogen (1:3) templates.}
For each dataset, we fix the target space group to $P1$, the space group detected in all the RE--Halogen reference crystals generated by FamilySpace~\citep{hua2026familyspace}. In $P1$, each atom occupies a separate Wyckoff orbit of multiplicity one ($1a$). For a unit cell with $N$ atoms, we therefore assign $N/4$ orbits to the rare-earth family and the remaining $3N/4$ to the halogen family. The model generates the individual elements, lattice parameters, and fractional coordinates.

\subsubsection{Baselines for Controllable Generation}
\label{app:conditional_benchmark}

We use the same $10{,}000$ MP-20 training templates for all comparisons (Appendix~\ref{app:generation_benchmark}). Each method receives the information its sampling procedure supports. We use the MP-20 model in Table~\ref{tab:training_recipes} for FamilySpaceV2 and evaluate the baselines without retraining.

\noindent\textbf{CrystalFormer.}
We specify the space group and the sequence of Wyckoff positions. For each orbit, we restrict the allowed elements to members of the requested family observed in the MP-20 training set. We sample autoregressively with temperature $1.0$ and top-$p=1.0$.

\noindent\textbf{WyFormer + DiffCSP++.}
We give WyFormer the target space group and the exact set of elements, but neither the stoichiometry nor the Wyckoff sequence. We then fix the species and Wyckoff positions predicted by WyFormer and use the DiffCSP++ checkpoint released with WyFormer to generate the lattice and coordinates from noise. The model receives no reference lattice or coordinates. We use a diffusion schedule with $1000$ time steps and a corrector step size of $10^{-5}$.

\noindent\textbf{CrystaLLM.}
We prompt CrystaLLM (\texttt{crystallm\_mp\_20\_small} checkpoint)
with the full unit-cell formula and the space group of the corresponding
crystal generated by FamilySpaceV2 before relaxation.
The prompt contains no Wyckoff positions.
We use a temperature of $0.8$, top-$k=10$, and a maximum of
$3000$ new tokens.
We evaluate the generated crystals against the corresponding target
conditions derived from the FamilySpaceV2-generated crystals.

\noindent\textbf{FamilySpace.}
We match each template to the corresponding MP-20 training structure by material ID. FamilySpace receives the target elemental family composition but no symmetry constraints. We sample with the EMA weights of the latent flow model and a batch size of $128$.

\noindent\textbf{SGFM.}
We provide the target space group and occupied Wyckoff positions with their multiplicities, but no elemental family labels or chemical formula. We use the released checkpoint for de novo generation and the official sampler with $200$ Euler steps. We set the slope parameters for the lattice and coordinates to $3$ and $5$, respectively.

\subsubsection{Control Metrics}
\label{app:control_metrics}

For each generation request $i$, let $g_i$ be the target space group number and $\mathbf{n}_i=(n_{i,1},\ldots,n_{i,10})$ the target numbers of atoms in the ten elemental families defined in Table~\ref{tab:element_families}.
For a template $\mathcal{T}_i$, we obtain $n_{i,r}=n_r(\mathcal{T}_i)$ by summing the multiplicities of the Wyckoff orbits assigned to family $r$.
The target family set is $F_i=\{r:n_{i,r}>0\}$.
We denote the corresponding quantities in the generated crystal by $\hat{g}_i$, $\hat{\mathbf{n}}_i$, and $\hat{F}_i$.
We detect the space group using a distance tolerance of $0.01$~\AA{} and an angle tolerance of $5^\circ$.

\noindent\textbf{Space group accuracy (SG)} requires an exact match between the detected and target space group numbers. A proper supergroup of the target does not count as a match.

\noindent\textbf{Family-set accuracy (Set)} requires every requested family to be present and no other family to occur. The number of atoms in each family may vary.

\noindent\textbf{Family-count accuracy (Count)} requires the number of atoms in each of the ten families to match the target exactly. We compare counts in the full unit cell without normalizing by cell size. For example, a cell with two rare-earth atoms and six halogen atoms satisfies Set but fails Count if the target specifies one rare-earth atom and three halogen atoms. Both metrics allow substitutions within each family.

\noindent\textbf{Joint accuracy (Joint)} requires the same crystal to satisfy both SG and Set. We also report a stricter joint accuracy (SG~+~Count) that requires both SG and Count.

We report each accuracy as a percentage over $M=10{,}000$ generation requests.
\begin{align*}
    \mathrm{SG} &= \frac{100}{M}\sum_{i=1}^{M}\mathbb{I}[\hat{g}_i=g_i],\\
    \mathrm{Set} &= \frac{100}{M}\sum_{i=1}^{M}\mathbb{I}[\hat{F}_i=F_i],\\
    \mathrm{Count} &= \frac{100}{M}\sum_{i=1}^{M}\mathbb{I}[\hat{\mathbf{n}}_i=\mathbf{n}_i],\\
    \mathrm{Joint} &= \frac{100}{M}\sum_{i=1}^{M}
    \mathbb{I}[\hat{g}_i=g_i]\,\mathbb{I}[\hat{F}_i=F_i],\\
    \mathrm{SG{+}Count} &= \frac{100}{M}\sum_{i=1}^{M}
    \mathbb{I}[\hat{g}_i=g_i]\,\mathbb{I}[\hat{\mathbf{n}}_i=\mathbf{n}_i].
\end{align*}
A missing crystal or an undefined measurement counts as a failure for the affected metric.
We evaluate crystals after MatterSim relaxation in Table~\ref{tab:mp20_controllable_hits} and before relaxation in Table~\ref{tab:mp20_familyspace_sgfm}.
Appendix~\ref{app:additional_control_results} reports the results under the stricter count criterion.

\subsubsection{Compositional and Structural Validity}
\label{app:validity}

Following FamilySpace~\citep{hua2026familyspace}, we count a crystal as valid only if both its composition and its structure pass the following checks.

\paragraph{Compositional validity.}
We use SMACT to test the reduced chemical formula. A composition passes if at least one assignment of oxidation states satisfies charge neutrality and the Pauling electronegativity rules. We accept single-element compositions and waive the ionic charge neutrality requirement for compositions that contain only metals.

\paragraph{Structural validity.}
After relaxation with MatterSim, we require a minimum distance of $0.5$~\AA{} between atoms under periodic boundary conditions and a unit-cell volume of at least $0.1$~\AA$^3$.

\subsubsection{Uniqueness and Novelty}
\label{app:uniqueness_novelty}

We compare relaxed crystals using the \texttt{StructureMatcher} class in pymatgen, with length, site, and angle tolerances of $0.2$, $0.3$, and $5^\circ$, respectively. We assess uniqueness (U) by matching generated crystals against one another and novelty (N) by matching them against a reference set. A crystal is novel if it has no match in that set. UN is the fraction of attempts that yield a crystal that is both unique and novel.

For MP-20, the reference set is the Alex--MP database distributed with MatterGen~\citep{zeni2025generative} (\texttt{reference\_MP2020correction.gz}). For MPTS-52, we use all $27{,}380$ structures in the original training set, including those that did not pass the checks for template preparation.

We report validity, U, N, and UN as percentages of all generation attempts, without filtering by validity or by the availability of a finite $E_{\mathrm{hull}}$.

\subsubsection{Structural Relaxation and Thermodynamic Stability}
\label{app:conditional_relaxation}

Following FamilySpace~\citep{hua2026familyspace}, we relax each crystal with MatterSim (\texttt{MatterSim-v1.0.0-1M})~\citep{yang2024mattersim}. We optimize the atomic positions and lattice parameters together using FIRE with \texttt{ExpCellFilter}. We set the force tolerance to $0.05$~eV/\AA{} and allow up to $3{,}000$ steps.

We apply \texttt{MaterialsProject2020Compatibility} corrections to the finite energies obtained after relaxation. For both datasets, we calculate the energy above the convex hull, $E_{\mathrm{hull}}$, using the MP2020 reference. We allow up to $60$ seconds per chemical system for this calculation.

Let $\mathcal{I}_{\mathrm{finite}}$ contain the indices of crystals with finite $E_{\mathrm{hull}}$ after relaxation. We use two energy thresholds to define the sets S and MS:
\begin{align}
    \mathrm{S} &= \{i\in\mathcal{I}_{\mathrm{finite}}:
    E_{\mathrm{hull},i}\leq 0~\mathrm{eV/atom}\},\\
    \mathrm{MS} &= \{i\in\mathcal{I}_{\mathrm{finite}}:
    E_{\mathrm{hull},i}\leq 0.1~\mathrm{eV/atom}\}.
\end{align}
S contains the stable crystals. MS includes all of S as well as crystals up to $0.1$~eV/atom above the reference hull. To count only crystals that are also unique and novel, we take the intersections
\begin{equation}
    \mathrm{SUN}=\mathrm{S}\cap\mathrm{U}\cap\mathrm{N},
    \qquad
    \mathrm{MSUN}=\mathrm{MS}\cap\mathrm{U}\cap\mathrm{N},
\end{equation}
where $\mathrm{U}$ and $\mathrm{N}$ are the sets of indices of unique and novel crystals, respectively. We determine these sets on all relaxed structures before restricting the stability analysis to crystals with finite hull energies. For each of S, SUN, MS, and MSUN, we divide the number of qualifying crystals by $|\mathcal{I}_{\mathrm{finite}}|$ and report the result as a percentage. The stability estimates rely on MatterSim energies, not on density functional theory calculations or experimental measurements.

Across all experiments, when MatterSim cannot evaluate a generated crystal due to the presence of certain elements, we draw additional samples using the same generation template and atom-count distribution to replace the unevaluable crystal.

\subsection{Additional Results on Controllable Crystal Generation}
\label{app:additional_control_results}

We extend the MP-20 evaluation in Table~\ref{tab:mp20_controllable_hits} by examining whether generated crystals contain the requested number of atoms in each elemental family.
Table~\ref{tab:mp20_family_count_control} reports family-count accuracy (Count) and the fraction of crystals that match both the target space group and the full family-count vector (SG~+~Count), as defined in Appendix~\ref{app:control_metrics}.
For CrystaLLM, we derive the target family counts from the full unit-cell formula in each prompt and use the prompted space group. For the other methods, we use the original MP-20 training templates.

\begin{table}[!ht]
    \caption{Composition and structure control on MP-20 after MatterSim relaxation (\%). Each method is evaluated on $10{,}000$ requests. Joint requires SG and Set, whereas SG~+~Count requires SG and exact per-family atom counts. The best results are highlighted in bold, and the second-best results are underlined.}
    \label{tab:mp20_family_count_control}
    \centering
    \small
    \setlength{\tabcolsep}{6pt}
    \renewcommand{\arraystretch}{1.1}
    \begin{tabular}{@{}lccccc@{}}
        \toprule
        Method & SG $\uparrow$ & Set $\uparrow$ & Count $\uparrow$
        & Joint $\uparrow$ & SG~+~Count $\uparrow$ \\
        \midrule
        CrystaLLM & 86.11 & 96.11 & 81.58 & 85.21 & 75.94 \\
        CrystalFormer & 84.13 & \textbf{99.98} & \textbf{99.98} & 84.13 & \underline{84.13} \\
        WyFormer + DiffCSP++ & \underline{89.41} & 98.25 & 32.61 & \underline{89.41} & 31.86 \\
        \midrule
        FamilySpaceV2 & \textbf{93.05} & \underline{99.86} & \underline{99.81}
        & \textbf{92.99} & \textbf{92.94} \\
        \bottomrule
    \end{tabular}
\end{table}

Of the $9{,}986$ FamilySpaceV2 outputs that match the requested family set, $9{,}981$ also match the exact number of atoms in each family.
The stricter criterion reduces joint accuracy by only $0.05$ percentage points, from $92.99\%$ to $92.94\%$.
FamilySpaceV2 achieves the highest SG~+~Count accuracy, exceeding CrystalFormer by $8.81$ percentage points.
CrystalFormer achieves the highest Count accuracy ($99.98\%$) by restricting the candidate elements for each prescribed Wyckoff orbit.
FamilySpaceV2 achieves $99.81\%$ while allowing every element observed during training as a decoding candidate.
WyFormer receives the target element set without stoichiometric constraints, which helps explain the gap between its Set ($98.25\%$) and Count ($32.61\%$) accuracies.

\noindent\textbf{Effect of relaxation.}
For FamilySpaceV2, Set and Count remain at $99.86\%$ and $99.81\%$, respectively, before and after relaxation.
Over the same $10{,}000$ requests, SG decreases from $98.71\%$ to $93.05\%$, and SG~+~Count decreases from $98.59\%$ to $92.94\%$.
MatterSim relaxation optimizes the atomic positions and lattice parameters while keeping the atomic species fixed, so the detected space group can change even when the family counts remain unchanged.

\end{document}